\documentclass[10pt, aps, prd, nofootinbib, twocolumn, superscriptaddress, floatfix]{revtex4-2}

\usepackage{amsmath,amssymb,mathtools,braket} 
\usepackage{newtxtext,newtxmath}
\usepackage{bm} 
\usepackage{esint}

\usepackage{array}
\usepackage{booktabs}
\usepackage{graphicx}
\usepackage{multirow}
\usepackage{ragged2e}
\usepackage{siunitx}
\usepackage{threeparttable}
\usepackage[normalem]{ulem}

\usepackage[dvipsnames]{xcolor}
\definecolor{reddish}{rgb}{0.7,0.2,0.0}  
\definecolor{blueish}{rgb}{0.1,0.1,1}
\usepackage[
  pagebackref=false,
  colorlinks=true,
  linkcolor=reddish,
  citecolor=blueish,
  filecolor=blue,
  urlcolor=magenta
]{hyperref}
\usepackage{comment}

\newcommand{\hyp}[1]{{\color{orange}[HYP: #1]}}

\begin{document}

\title{When Gravity Bends Light Away: Concave Gravitational Lensing and the Optical Demagnification of Black Hole Shadows}

\author{Rahul Kumar Walia}\email{rahul.phy3@gmail.com}
\affiliation{Mullard Space Science Laboratory, University College London, Holmbury St. Mary, Dorking, Surrey RH5 6NT, UK}
\affiliation{Department of Physics, Netaji Subhash University of Technology, New Delhi 110078, India}
\author{Hung-Yi Pu}
\affiliation{Department of Physics, National Taiwan Normal University, No. 88, Sec. 4, Tingzhou Rd., Taipei 116059, Taiwan, R.O.C.}
\affiliation{Center of Astronomy and Gravitation, National Taiwan Normal University, No. 88, Sec. 4, Tingzhou Road, Taipei 116059, Taiwan}
\affiliation{Institute of Astronomy and Astrophysics, Academia Sinica, 11F of Astronomy-Mathematics Building, AS/NTU No. 1, Sec. 4, Roosevelt Rd., Taipei 106216, Taiwan, R.O.C.}
\author{Chi-kwan Chan}
\affiliation{Steward Observatory and Department of Astronomy, University of Arizona, 933 N. Cherry Avenue, Tucson, AZ 85721, USA}
\author{Ziri Younsi}
\affiliation{Mullard Space Science Laboratory, University College London, Holmbury St. Mary, Dorking, Surrey RH5 6NT, UK}

\begin{abstract}
Can a black hole cast a shadow smaller than its photon sphere or even its event horizon? In Schwarzschild spacetime, conventional convex gravitational lensing yields a shadow larger than both these characteristic length scales. We demonstrate that this hierarchy is not universal, even among asymptotically flat, static, and spherically symmetric black holes with positive ADM mass. We develop a local geometrical characterization of gravitational light bending in terms of the inward radial curvature $\kappa$ of null trajectories projected onto an areal-radius-anchored Euclidean reference geometry. Its sign distinguishes locally convex ($\kappa>0$) from locally concave ($\kappa<0$) lensing, corresponding to light bending toward and away from the black hole, respectively. This diagnostic reveals partial concave gravitational lensing, in which light rays undergo both inward and outward bending along their trajectories, even when the net deflection is positive. Using the parametrized Johannsen--Psaltis family of black hole spacetimes, we demonstrate that sufficiently strong concave lensing can reduce the asymptotic shadow below the size of the exterior unstable photon sphere and even the event horizon. Black holes with identical masses, horizon radii, and photon sphere radii can thus cast markedly different shadows, while identical shadow sizes can arise from optical enlargement or contraction of photon spheres of different radii. General relativistic radiative transfer calculations across several accretion models reveal distinct imaging features, including modified photon-ring morphology, reduced brightness asymmetry, and, in extreme cases, an unresolved central brightness depression at the nominal angular resolution of the Event Horizon Telescope. These findings reveal a degeneracy between the intrinsic length scales of black holes and their gravitationally lensed appearance, with important implications for parameter inference and horizon-scale tests of gravity.


\end{abstract}

\maketitle

\section{Introduction}
Gravitational lensing offers a direct probe of spacetime geometry through the propagation of light, particularly in the strong-gravity regime. The horizon-scale images of black holes (BHs) obtained by the Event Horizon Telescope (EHT) have opened a new avenue for observational tests of gravity in this regime \cite{EventHorizonTelescope:2019pgp,EventHorizonTelescope:2019dse,EventHorizonTelescope:2022wkp}. Although the observed image morphology depends on both the underlying spacetime geometry and the distribution, dynamics, and radiative properties of the surrounding plasma, the geometric shadow boundary is governed entirely by the spacetime geometry and the observer's inclination \cite{Bardeen, Perlick:2021aok, Ozel:2021ayr}. This boundary is delineated by critical null geodesics that asymptotically approach unstable photon orbits and separate captured from scattered light rays \cite{Narayan:2019imo,Younsi:2021dxe,Perlick:2021aok}. The shadow size thus reflects not only the characteristic length scales associated with these orbits but also their optical mapping onto the observer's image plane. Understanding this mapping is essential for uncovering the optical properties of BH spacetimes and interpreting horizon-scale observations in the strong-gravity regime.

Gravitational lensing by compact objects is conventionally associated with the bending of light toward the gravitational lens \cite{Einstein:1936llh,Virbhadra:1999nm,Perlick:2004tq}, analogous to the action of a convex optical lens. In the Schwarzschild BH spacetime, this behavior is accompanied by the familiar hierarchy between the asymptotic shadow radius $R_{\rm Sh}$, the photon sphere radius $r_{\rm p}$, and the event horizon radius $r_{\rm h}$,
\begin{equation}
    R_{\rm Sh} > r_{\rm p} > r_{\rm h},
    \label{eq1}
\end{equation}
where $r_{\rm p}$ and $r_{\rm h}$ are geometrically defined areal radii. How large a BH shadow appears relative to its photon sphere depends on how the spacetime geometry maps critical null trajectories onto the distant observer's screen. More generally, asymptotically flat, static, and spherically symmetric BHs of ADM mass $M$ in general relativity (GR) satisfying appropriate energy conditions, hold the bounds $ 3\sqrt{3}/2\,r_{\rm h} \leq \sqrt{3}\,r_{\rm p}\leq R_{\rm Sh}\leq 3\sqrt{3}M$, with the Schwarzschild BH saturating them \cite{Cvetic:2016bxi,Yang:2019zcn,KumarWalia:2026hza}. These bounds relate the observable shadow size to the intrinsic length scales of the BH spacetime, but their validity rests on specific assumptions about the exterior geometry. Once these assumptions are relaxed, the existence of an exterior unstable photon sphere does not, by itself, establish that the BH shadow is larger than these characteristic length scales. This raises two closely related questions: Is gravitational lensing by compact objects necessarily convex? Can a BH cast a shadow smaller than its photon sphere or even its event horizon, and if so, under what conditions?

Departures from conventional convex gravitational lensing have been investigated in a variety of settings, including negative–mass objects and phenomenological repulsive gravitational lenses \cite{Izumi:2013tya,Cramer:1994qj,Kitamura:2013tya,Safonova:2001vz,Nakajima:2014nba}, wormholes exhibiting negative deflection angles \cite{Halla:2022xce,Safonova:2001vz,Shaikh:2017zfl}, cosmological underdensities acting as effective concave lenses \cite{Tomita:1990sk}, and outward light deflection in the presence of dark energy \cite{He:2017alg}. Repulsive gravitational lensing can produce distinctive optical signatures, including radial image elongation \cite{Izumi:2013tya,Cramer:1994qj,Safonova:2001vz} and negative gravitational time delays \cite{Nakajima:2014nba}, in contrast to the tangential image elongation and positive gravitational time delays typically associated with attractive lenses. The net light deflection angle, however, does not fully capture the local bending of light: a trajectory with positive net deflection may contain outward-bending segments whose contributions are outweighed by inward bending elsewhere. Similarly, $R_{\rm Sh} > r_{\rm p}$ does not necessarily imply that critical light rays undergo convex lensing throughout their trajectories. Conventional measures of gravitational deflection may thus conceal qualitatively distinct, for e.g. partial concave, lensing behavior. This motivates a local geometrical characterization of gravitational light bending. Of particular interest is how concave lensing manifests in the optical mapping from the unstable photon sphere to the asymptotic shadow.

To investigate this behavior, we characterize gravitational light bending locally by the inward radial component of the curvature vector, $\kappa\equiv\boldsymbol{K}\cdot(-\boldsymbol{e}_r)$, of spatially projected null geodesics in an areal–radius–anchored Euclidean reference geometry. Its sign distinguishes locally convex ($\kappa>0$) from locally concave ($\kappa<0$) lensing, corresponding to bending toward and away from the central object, respectively. We term lensing along trajectories exhibiting both inward- and outward-bending segments \textit{partial concave gravitational lensing}. While globally convex lensing yields $R_{\rm Sh} > r_{\rm p}$, optical contraction of shadow $R_{\rm Sh} < r_{\rm p}$ requires finite outward-bending segment along the critical trajectories, although their presence alone does not necessarily imply contraction. 

We demonstrate these lensing regimes using the static Johannsen--Psaltis (JP) family of parametrized BH spacetimes \cite{Johannsen:2011dh}, which provides a controlled phenomenological framework for deforming the exterior geometry while retaining the Schwarzschild values of the ADM mass and horizon radius. We show that gravitational lensing by JP BHs need not be exclusively convex and that partial concave lensing can be sufficiently strong to overturn the conventional hierarchy of characteristic radii, yielding
\begin{equation}
    r_{\rm p}\geq R_{\rm Sh}>r_{\rm h},
    \qquad \text{or even} \qquad
    r_{\rm p}>r_{\rm h}\geq R_{\rm Sh}.
\end{equation}
Remarkably, the asymptotic photon-capture cross section of a BH can become smaller than the geometrical cross section of its event horizon, despite the presence of an exterior unstable photon sphere $r_{\rm p}>r_{\rm h}$. 

These distinct lensing regimes have important implications for interpreting horizon–scale BH images. Light rays that would otherwise intersect the BH horizon in a conventional convex spacetime can escape to infinity in a partially concave spacetime, yielding smaller shadows. Consequently, BHs with identical masses, horizon radii, and photon sphere radii can exhibit markedly different shadow sizes and, for a fixed accretion and emission model, image morphologies. Conversely, although shadow degeneracy among BH spacetimes is well established \cite{Lima:2021las,Kumar:2020yem}, we demonstrate that it can extend across qualitatively distinct lensing regimes, with identical shadow sizes arising for either $r_{\rm p} \leq R_{\rm Sh}$ or $r_{\rm p} > R_{\rm Sh}$. Shadow–size degenerate BHs, therefore, need not be lensing and geometrically degenerate. Since inferring $M/D$ from the observed emission-ring size requires a spacetime- and emission-dependent calibration \cite{Medeiros:2026wdl}, this in the concave lensing regime can differ substantially from that obtained in Schwarzschild or Kerr spacetimes. As a result, the same observed ring size may yield markedly different estimates of $M/D$ when interpreted within Schwarzschild and JP spacetimes. Moreover, because the image morphology is additionally shaped by plasma dynamics and radiative processes, a substantially smaller geometric shadow need not be accompanied by a correspondingly smaller emission ring. To establish how concave lensing manifests in observable images, we perform general relativistic radiative transfer (GRRT) calculations across several accretion configurations, including radiatively inefficient accretion flows (RIAF) relevant to the primary EHT targets, M87$^{\star}$ and Sgr~A$^{\star}$. 

The main contributions of this work are threefold: (i) developing a local geometrical characterization of inward and outward light bending in terms of the radial curvature of projected light trajectories onto a reference geometry, (ii) identifying the horizon-scale imaging signatures of BHs exhibiting concave gravitational lensing, and (iii) investigating the breakdown of conventional shadow-size hierarchies in such spacetimes.

The remainder of this paper is organized as follows. In Sec.~\ref{Sec:II}, we introduce the parametrized JP spacetime. In Sec.~\ref{Sec:III}, we develop a local geometrical formalism to distinguish concave from conventional convex lensing and examine the resulting shadow-size hierarchies. In Sec.~\ref{Sec:IV}, we perform GRRT calculations for various accretion flow models to assess how departures from convex lensing manifest themselves in the observed image morphology. Section~\ref{Sec:V} presents a detailed investigation of the imaging signatures of RIAF. We summarize our findings and discuss their implications in Sec.~\ref{Sec:VI}. Appendices \ref{Appendix-Curvature} and \ref{Appendix-NGC} provide further details on the radial curvature as a local diagnostic of gravitational lensing and a comparison of null geodesic congruences in spacetimes exhibiting convex and concave lensing, respectively. Appendix \ref{Appendix-Shadow} provides a
complementary discussion of the shadow size.

\section{Parametrized Black Hole Spacetime}\label{Sec:II}
We consider a static and spherically symmetric spacetime described, in areal-radius coordinates ($t, r, \vartheta, \varphi$), by the line element
\begin{eqnarray}
{\rm d}s^2 = -A(r)\,{\rm d}t^2 + B(r)\,{\rm d}r^2 + r^2 ({\rm d}\vartheta^2 + \sin^2\vartheta {\rm d}\phi^2), \label{JP-Metric}
\end{eqnarray}
where
\begin{equation}
\begin{aligned} 
A(r)&=f(r)(1+h(r)),\;\; B(r)=\frac{1+h(r)}{f(r)},\\ 
f(r)&=1-\frac{2 M }{r},\;\; h(r)=\sum_{k=1}^{\infty}\epsilon_k\left(\frac{M}{r}\right)^k\;. 
\end{aligned} \label{JP-Metric1} 
\end{equation}
The function $h(r)$ parametrizes phenomenological deviations from the Schwarzschild vacuum spacetime and is considered here as an expansion in powers of $M/r$ to retain asymptotic flatness. The dimensionless coefficients $\epsilon_k$ quantify deviations from the Schwarzschild geometry, which is recovered when $\epsilon_k=0$ for all $k$. This parametrization is the same as the one employed in the static limit of the Johannsen--Psaltis framework \cite{Johannsen:2011dh}. A metric of similar form also arises as a nonspinning solution in dynamical quadratic-curvature theories of gravity coupled to scalar fields \citep{Yunes:2011we}. 
Additionally, it may formally be interpreted within GR as being sourced by an effective anisotropic stress-energy tensor $\mathcal{T}_{\mu\nu}=\mathcal{G}_{\mu\nu}$ (in natural units). Within GR, it violates some of the energy conditions in the exterior region. In the present analysis, however, Eqs.~(\ref{JP-Metric}) and (\ref{JP-Metric1}) are treated as purely phenomenological spacetimes rather than being tied to a particular gravity action. This distinction allows us to qualitatively isolate the signatures of strong-field deformation independently of the field equations that might underlie it.

The spacetime (\ref{JP-Metric}) always possesses a curvature singularity at $r=0$, while depending on the values of $\epsilon_k$, additional curvature singularities may occur on two-surfaces either inside or outside the event horizon. Accordingly, Eq.~(\ref{JP-Metric}) generally describes both BH spacetimes, hereafter referred to as JP BHs, and naked singularities spacetimes. To ensure a regular BH exterior, we impose $0<1+h<\infty$ throughout the exterior region. What is particularly interesting about JP BHs is that the event horizon radius is completely independent of the deviation parameters ${\epsilon_k}$ and remains fixed at $r_{\rm h}=2M$. Furthermore, these BHs interestingly retain the Schwarzschild values of the surface gravity $\kappa=1/(4M)$ and Hawking temperature $T_{\rm H}=1/(8\pi M)$. Thus, the deviation parameters remain hidden from the horizon geometry and Hawking temperature.

Metric (\ref{JP-Metric}) is asymptotically flat, and to identify $M$ with the ADM mass and ensure consistency with the weak-field limit, we set $\epsilon_1=0$. Furthermore, to keep the parameter space tractable, we restrict the analysis to the two leading non-vanishing deviation parameters, $\epsilon_2$ and $\epsilon_3$, setting $\epsilon_i=0$ for $i\geq4$. Higher-order terms are nevertheless not expected to alter the qualitative results, as they are progressively suppressed by increasing powers of $M/r$. Throughout this work, we exclude naked singularity spacetimes and focus only on the two-parameter $(\epsilon_2,\epsilon_3)$ family of JP BHs with regular exterior geometries\footnote{A detailed analysis of the energy--momentum tensor, energy conditions, and related geometrical and observational properties of the JP spacetime (\ref{JP-Metric}), including the implications of multiple photon spheres and naked singularities, is deferred to a companion study currently in preparation.}.

Despite sharing the same ADM mass $M$ and horizon radius $r_{\rm h}=2M$, Schwarzschild and JP BHs can exhibit distinct exterior geometries and hence different observational signatures, making the JP family a useful framework for exploring departures from conventional gravitational lensing. In the analysis that follows, we exploit this framework to investigate the nature of gravitational light bending and its implications for the hierarchy of characteristic BH radii, thereby addressing the central questions posed in the Introduction.

\section{Convex Vs Concave Gravitational Lensing}\label{Sec:III}
An interesting property of the metric (\ref{JP-Metric}) with (\ref{JP-Metric1}) is that its $(t,r)$--sector is conformally related to that of the Schwarzschild spacetime. Consequently, provided $1+h(r)$ remains positive definite in the exterior region, radial null geodesics in JP spacetimes coincide with their Schwarzschild counterparts, although their affine parametrization need not coincide. The deviation parameters $\epsilon_k$ therefore affect only non-radial null geodesics.

\begin{figure*}
\begin{tabular}{c c}
    \includegraphics[width=0.5\linewidth]{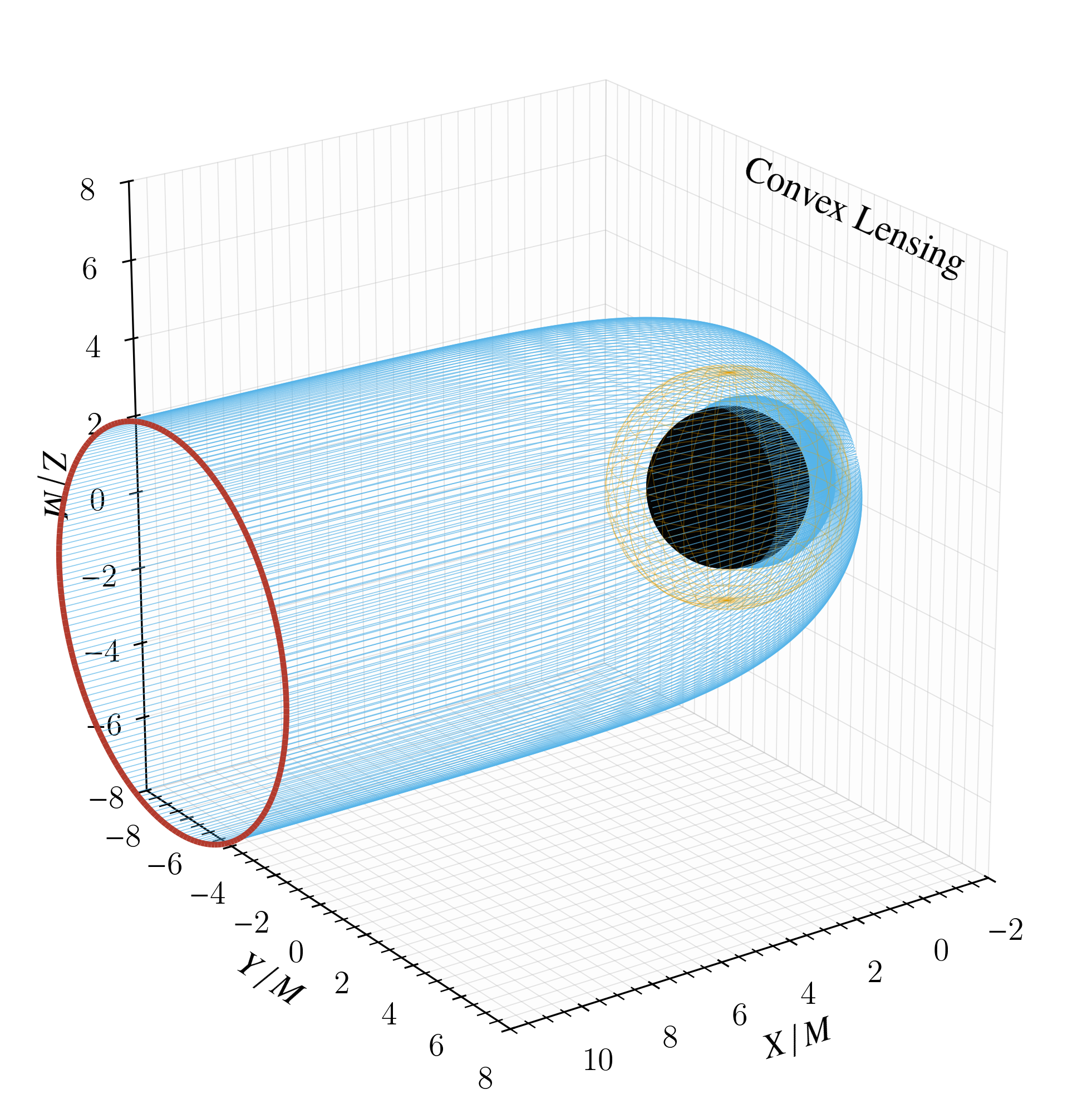}&
    \includegraphics[width=0.5\linewidth]{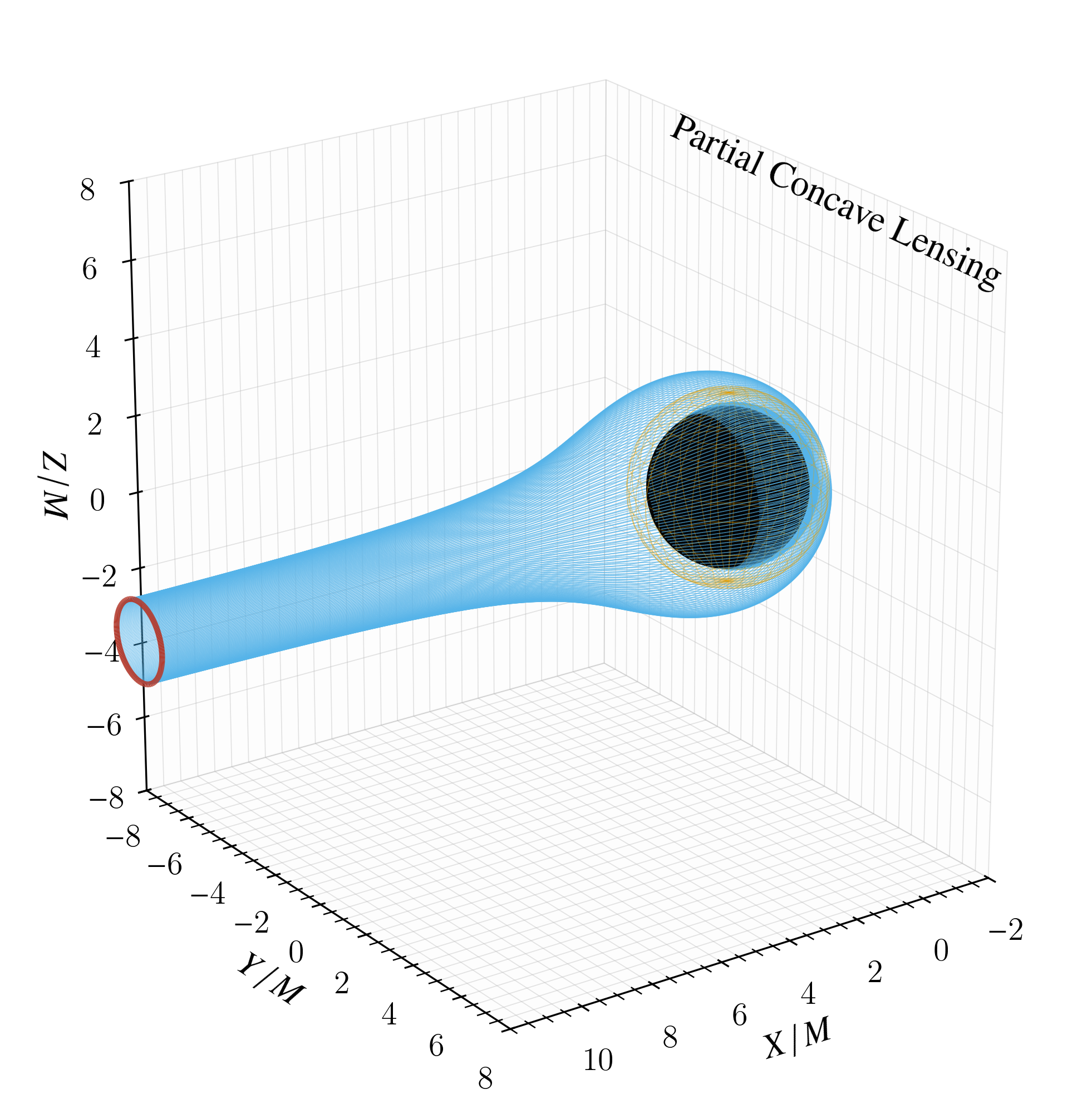}
\end{tabular}
    \caption{\justifying Comparison of light-ray bundles in the Schwarzschild (left) and deformed Johannsen–Psaltis (JP; right) BH spacetimes. Blue curves trace initially parallel light rays with a circular cross section (red ring) of initial radius $R(\tau_i)$. The black surface and orange wireframe denote the event horizon and unstable photon sphere, respectively. In the Schwarzschild spacetime, the bundle progressively contracts, $R(\tau)<R(\tau_i)$ for $\tau>\tau_i$, until it converges at a caustic, where $R(\tau_{c1})=0$, before reexpanding and crossing the horizon––illustrating characteristic convex gravitational lensing. In the JP spacetime, by contrast, the light rays initially bend outward, causing the bundle to expand beyond its initial radius, $R(\tau)>R(\tau_i)$ over a finite interval. Only in the immediate vicinity of the BH do the rays bend inward, causing the bundle to contract, recover its initial radius, and eventually converge at a caustic, $R(\tau_{c2})=0$, before reexpanding and crossing the horizon. This finite segment of defocusing followed by focusing before hitting a caustic is a manifestation of partial concave gravitational lensing. The initial bundle radii are $5.0M$ for the Schwarzschild BH and $1.0M$ for the JP BH, with $\epsilon_2=10$, $\epsilon_3=100$, $r_{\rm h}=2M$, and $r_{\rm p}=2.45M$.}
    \label{fig:Light_Beam}
\end{figure*}
\begin{figure}
    \begin{tabular}{c c}
        \includegraphics[width=0.5\linewidth]{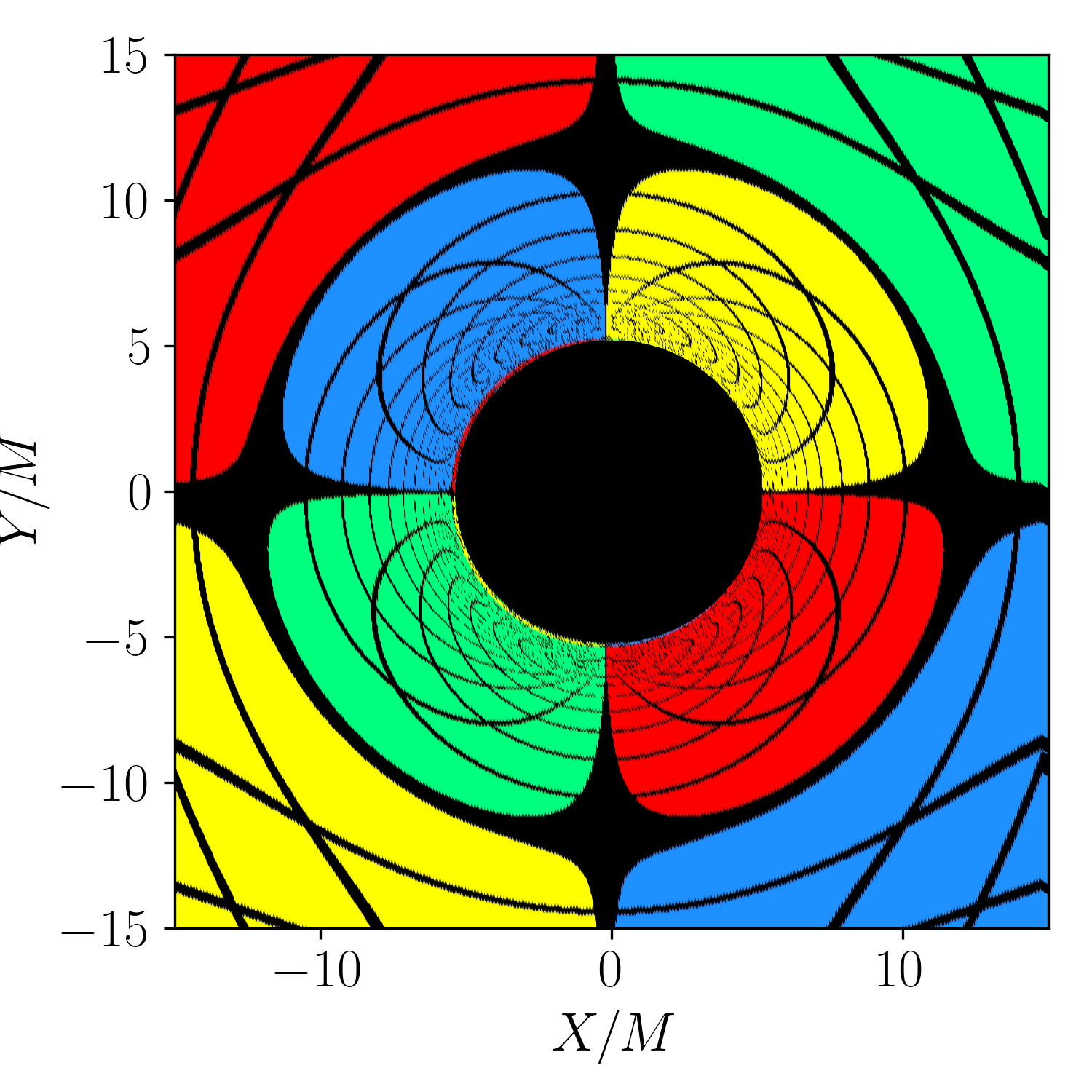} & 
        \includegraphics[width=0.5\linewidth]{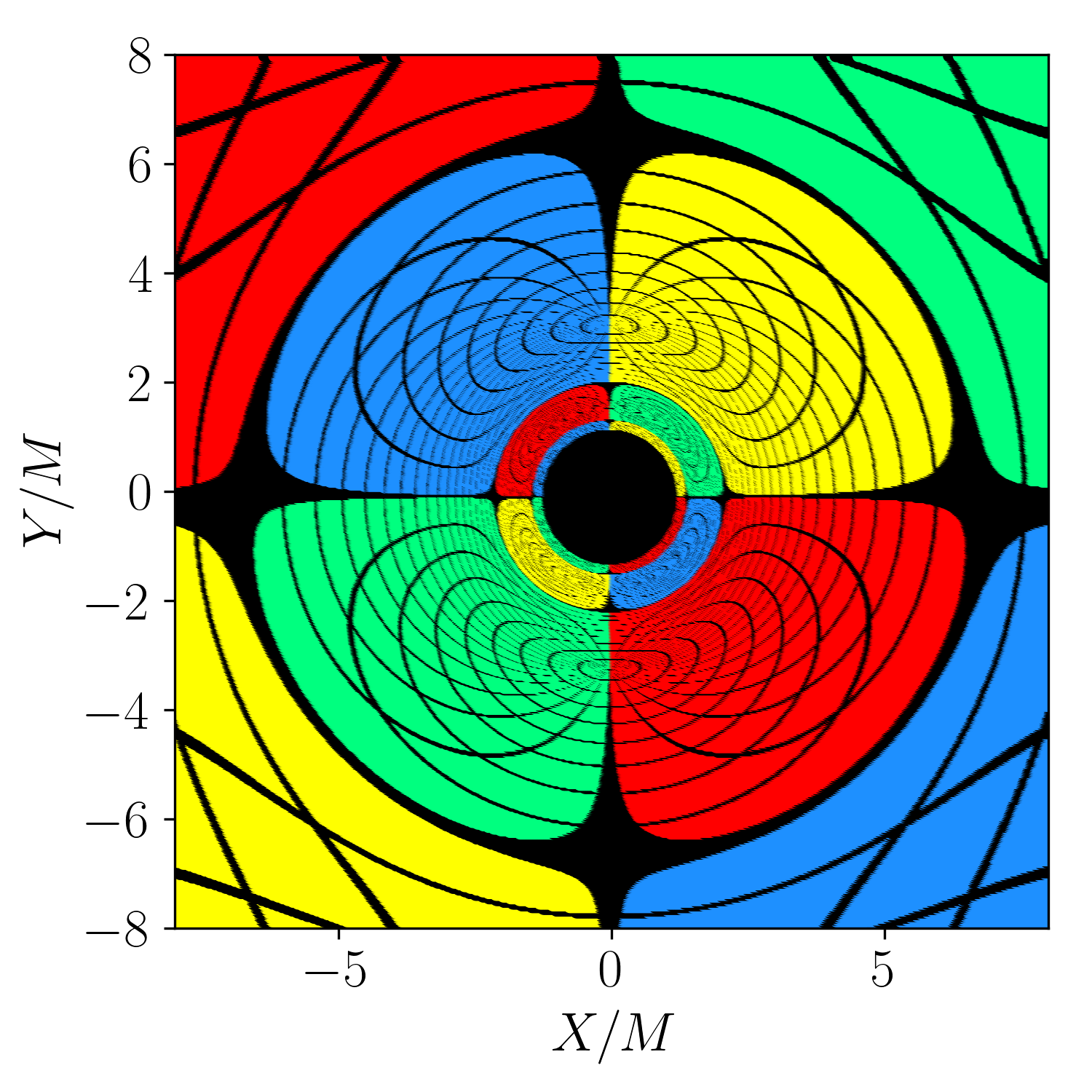}
    \end{tabular}
    \caption{\justifying Gravitationally lensed images of a celestial sphere of radius $r = 30M$ surrounding a BH at its center, with an observer located at $r = 18M$ away from its center. Different colors denote different quadrants of the celestial sphere. Gravitational lensing distorts lines of constant longitude and latitude. Left: Schwarzschild BH. Right: JP BH with $\epsilon_2 = 200$, $\epsilon_3 = 200$. The central black disk denotes the BH shadow. Although both BHs have identical horizon sizes, \textit{concave} gravitational lensing in the JP spacetime makes the apparent shadow significantly smaller compared to the Schwarzschild case.}    \label{fig:celestial_Sphere}
\end{figure}
\begin{figure*}
    \centering
    \includegraphics[width=\linewidth,height=0.2\textheight,keepaspectratio]{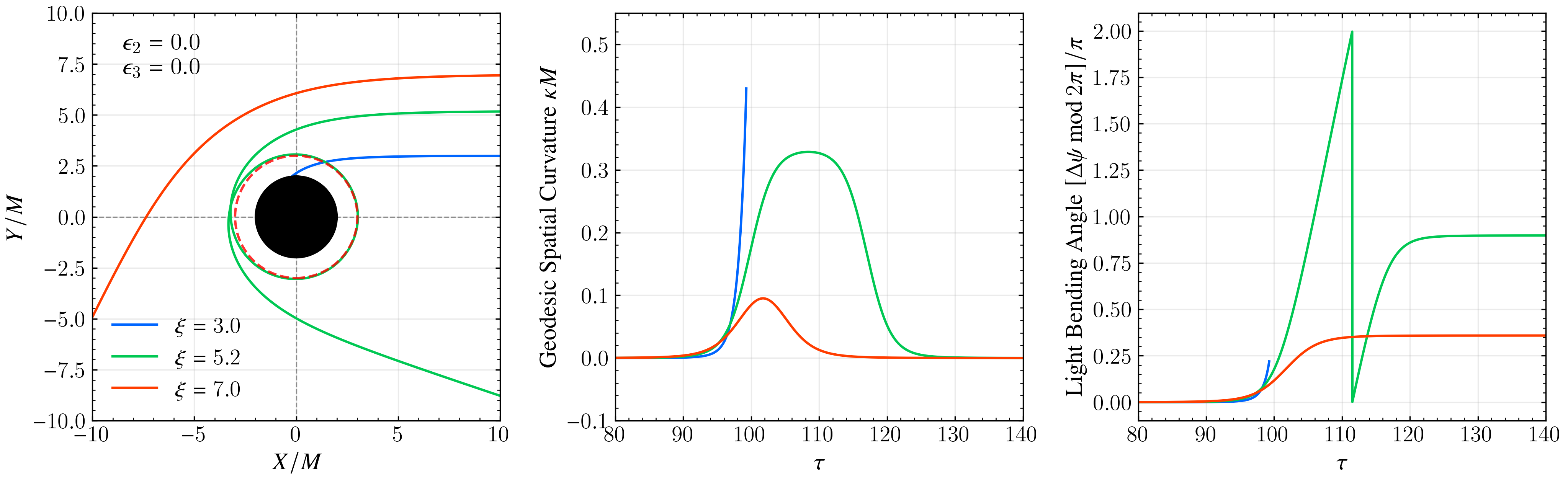}\\
    \includegraphics[width=\linewidth,height=0.2\textheight,keepaspectratio]{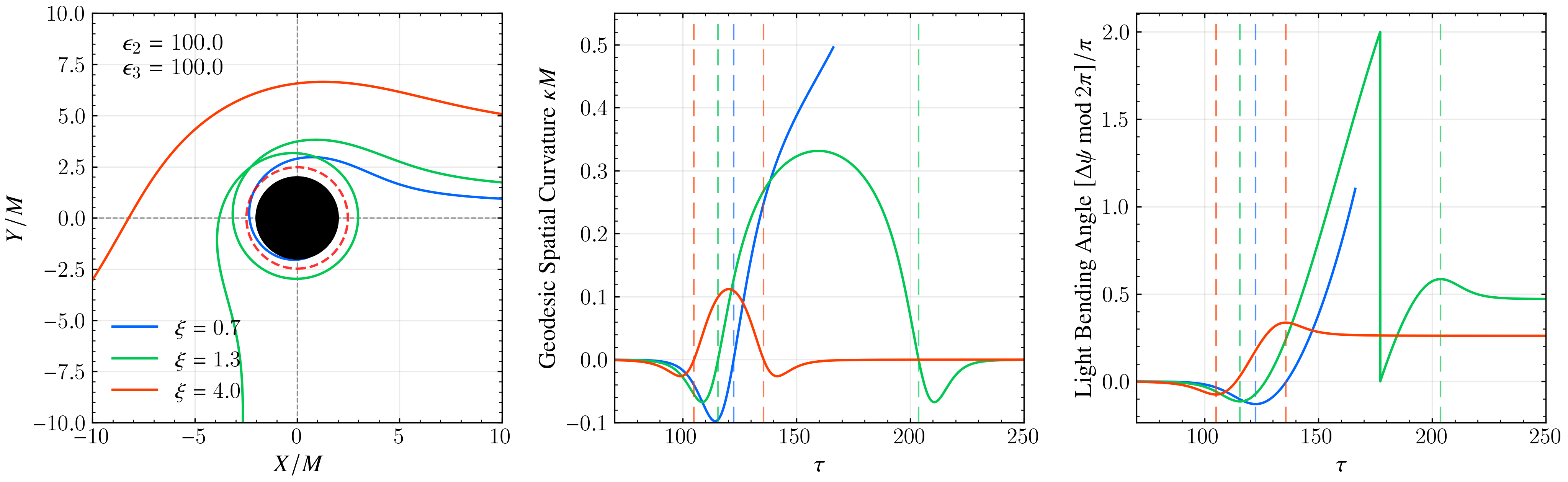}
    \caption{\justifying Comparison of equatorial null geodesics and their lensing diagnostics in the Schwarzschild (top row) and deformed Johannsen–Psaltis (JP; bottom row) BH spacetimes; both BHs have horizon at $r_{\rm h}=2M$. Lensing is locally characterized by the radial component (pointing towards the BH), $\kappa(\tau)$, of the curvature vector of the trajectories projected onto a reference Euclidean space and the accumulated bending angle $\Delta\psi(\tau)$ (see Sec.~\ref{Sec:III}). Positive and negative $\kappa$ identify locally convex and concave lensing, respectively. In Schwarzschild spacetime, $\kappa(\tau)\geq 0$ and $\Delta\psi(\tau)\geq 0$ throughout, reflecting conventional convex lensing. In the JP spacetime, by contrast, ingoing rays initially bend away from the BH, yielding $\kappa(\tau)<0$ and $\Delta\psi(\tau)<0$, before bending inward at smaller radii, where $\kappa(\tau)>0$. Similarly, $\Delta\psi(\tau)$ turns positive. This illustrates partial concave lensing of light rays in JP spacetime. Curvature $\kappa(\tau)$ changes sign and the zero crossings occur in pairs along the ingoing and outgoing branches of scattering trajectories, marking local extrema of $\Delta\psi(\tau)$, as indicated by the vertical dashed lines. Notably, along the ingoing branch, the accumulated convex and concave bending contributions exactly cancel at a point where $\Delta\psi(\tau)=0$.}
    \label{fig:Lensing_Main_Figure}
\end{figure*}
\begin{figure}
    \centering
    \includegraphics[width=1.0\linewidth]{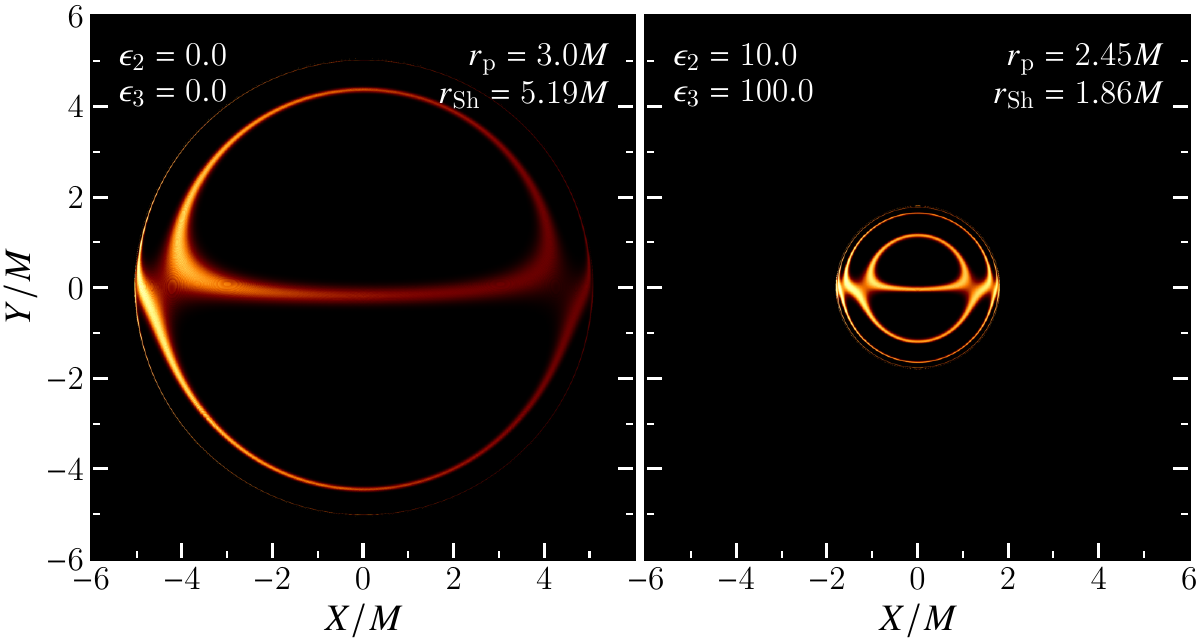} 
    \caption{\justifying Comparison of the direct lensed image of the equatorial event horizon (the left-rotated D shape), i.e., the inner shadow, and its first-order lensed image for Schwarzschild (left) and JP (right) BHs viewed at an inclination of $85^{\circ}$. Each image is individually normalized to its maximum intensity. The horizon radius is fixed at $r_{\rm h}=2M$ in both cases. In contrast to the Schwarzschild BH, the lensed horizon of the JP BH appears significantly smaller than its physical size, providing a signature of partial concave lensing. The emission is coming from an equatorial emission ring of thickness $0.1 M$ orbiting just outside the BH horizon.}
    \label{fig:Inner_Shadows}
    \centering
        \includegraphics[width=1\linewidth]{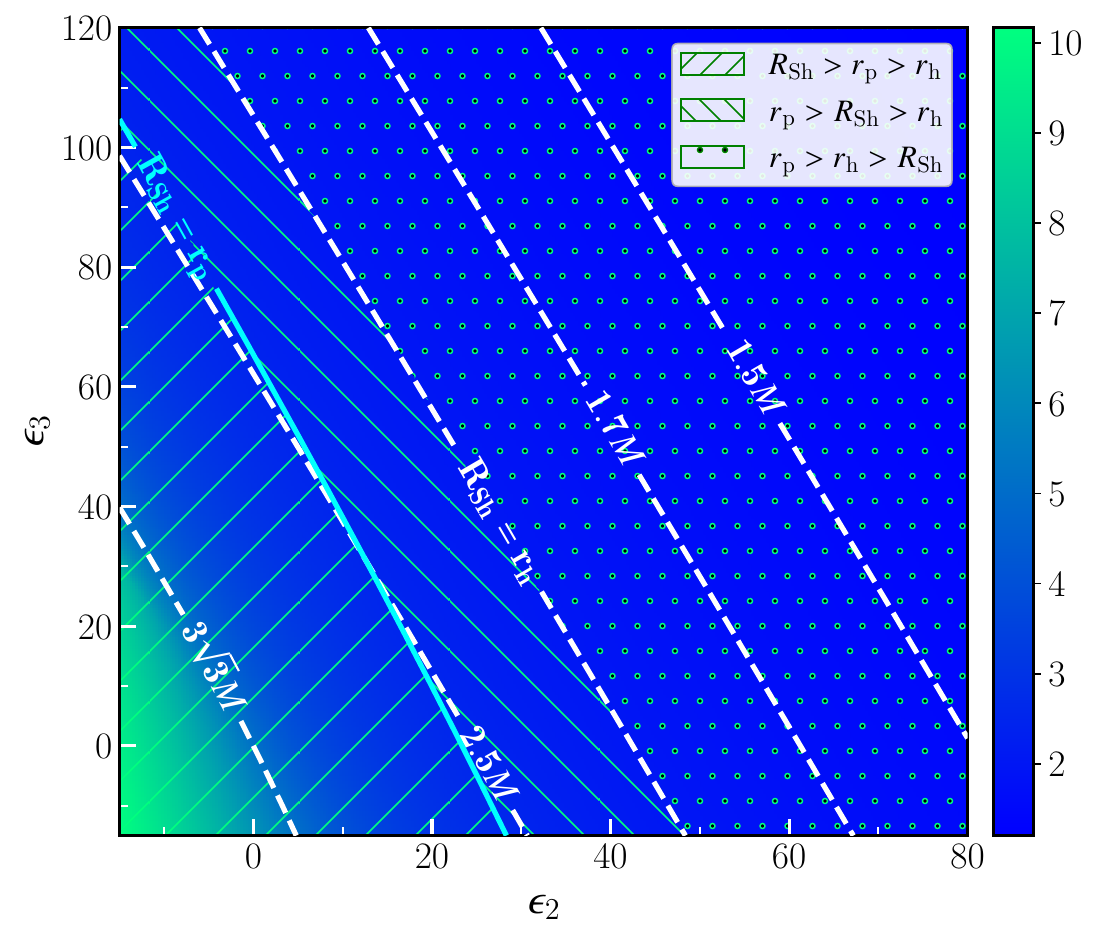}
    \caption{\justifying Shadow radius $R_{\rm Sh}$ as a function of the JP BH deviation parameters $(\epsilon_2, \epsilon_3)$, with white contours highlighting the degeneracy among BH models exhibiting identical shadow sizes. The horizon radius is independent of $(\epsilon_2, \epsilon_3)$. The extent of convex or concave gravitational lensing experienced by light rays from the unstable photon sphere to the observer's screen determines how big or small the photon sphere can be to produce a shadow of a given size. This endows the JP spacetime with a rich gravitational lensing phenomenology: depending on $(\epsilon_2,\epsilon_3)$, the apparent shadow may be larger than, comparable to, or smaller than the photon sphere, and may even be smaller than the horizon radius, as indicated by the distinct hatched regions. Notably, a fixed shadow size does not uniquely determine the underlying photon sphere radius. For instance, $R_{\rm Sh}=2.5M$ can correspond to BHs with markedly different photon sphere radii with $r_{\rm p} \leq R_{\rm Sh}$ or $r_{\rm p} > R_{\rm Sh}$.
}\label{fig:parameter_space}
\end{figure}

The tangent vector $k^{\mu}\equiv dx^{\mu}/d\tau$ to a null geodesic in the spacetime (\ref{JP-Metric}), parametrized by two independent impact parameters $\eta$ and $\xi$, can be expressed as
\begin{eqnarray}
	k^{\mu}_{\pm r, \pm \vartheta}(\tau, \eta, \xi) &=&\Big\{ \frac{1 }{A},\; \pm \frac{1}{\sqrt{A B}}\sqrt{ 1  -(\eta+\xi^2) \frac{A}{r^2}  }, \nonumber\\
	&&\pm \frac{1}{r^2}\sqrt{\eta-\xi^2\cot^2\vartheta},\; \frac{\xi }{r^2\sin^2\vartheta}\Big\},\label{Eq.NGC1}
\end{eqnarray}
where $\tau$ is an affine parameter, and the signs $\pm r$ and $\pm \vartheta$ distinguish, respectively, the outgoing/ingoing branches of radial motion and the branches of polar motion directed toward the south/north pole. Null geodesics with critical impact parameters satisfying $\eta_p+\xi_p^2=\left.r^2/A\right|_{r_{\rm p}}$ asymptotically approach the unstable photon sphere of radius $r_{\rm p}$ when directed inward from asymptotic infinity. For a distant static observer in the asymptotically flat region, these critical impact parameters trace a circular \textit{critical curve} on the image plane, delineating the BH shadow in the presence of surrounding optically thin emission. The shadow boundary thus corresponds to the gravitationally lensed image of the unstable photon sphere, with radius $R_{\rm Sh}=(\eta_p+\xi_p^2)^{1/2}$ (see Ref.~\cite{Perlick:2021aok} for a review). A particularly interesting geometrical interpretation arises in optical geometry: In the static exterior region, $A,B>0$, equatorial null geodesics can be described as \textit{spatial geodesics} of the associated two-dimensional optical metric $g^{\rm op}_{\mu\nu}$ \cite{Gibbons:2008rj} (see Appendix~\ref{Appendix-Curvature} for details). The shadow radius can therefore be identified with the optical circumferential radius, $\rho_{\rm op}{(r)}=\sqrt{g^{{\rm op}}_{\varphi\varphi}}=r/\sqrt{A}$, evaluated at the unstable photon sphere\footnote{Depending on the deviation parameters, JP BHs may admit multiple photon spheres, both stable and unstable, satisfying $rA'-2A=0$. Here, we restrict attention to BH configurations with a single exterior unstable photon sphere.}, i.e., $R_{\rm Sh}=\rho_{\rm op}{(r_{\rm p})}$.


To quantify the relative sizes of the shadow and the photon sphere\footnote{The radial variable $r$ in the metric~(\ref{JP-Metric}) is the areal radius, defined geometrically by $r \equiv \sqrt{\mathcal{A}/(4\pi)}$, where $\mathcal{A}$ is the proper area of a symmetry two-sphere. Thus, $r_{\rm p}$ represents the geometrically invariant areal radius of the photon sphere rather than a coordinate–dependent radial location.}, we introduce the dimensionless optical scaling factor $\alpha$: 
\begin{equation}
    \!\!\alpha \equiv \frac{R_{\rm Sh}}{r_{\rm p}}=\frac{1}{\sqrt{A(r_{\rm p})}};\;\; \alpha= \left.\frac{\int_{0}^{2\pi}\sqrt{g^{{\rm op}}_{\varphi\varphi}}\rm d\varphi}{\int_{0}^{2\pi}\sqrt{g_{\varphi\varphi}}\rm d\varphi}\right|_{r_{\rm p}}=\frac{\rho_{\rm op}(r_{\rm p})}{r_{\rm p}}.\label{Eq:Shadow_Scaling}
\end{equation}
Here, the asymptotic normalization $A(r)\rightarrow 1$ as $r\rightarrow\infty$ is understood. From Eq.~(\ref{Eq:Shadow_Scaling}), $\alpha$ can be defined as the ratio of the \textit{optical circumferential radius} to the \textit{spacetime circumferential radius} at the unstable photon sphere; under spherical symmetry, the latter is the same as the areal radius $r_{\rm p}$. Equivalently, it coincides with the gravitational redshift factor, $1+z=\alpha$, for photons emitted at $r_{\rm p}$ and received at infinity [see Appendix \ref{Appendix-Shadow}]. Geometrically, $\alpha$ measures the net optical magnification or demagnification of the unstable photon sphere into the asymptotic shadow induced by the gravitational field\footnote{Equivalently, $\alpha=\theta_{\rm Sh}/\theta_{\rm flat}$, where $\theta_{\rm Sh}$ is the angular radius of the shadow measured by an asymptotically distant observer, and $\theta_{\rm flat}$ is the angular radius subtended by a sphere of radius $r_{\rm p}$ at the same distance in Euclidean space.}. The regimes $\alpha>1, \alpha=1$, and $\alpha<1$ therefore correspond, respectively, to a shadow that is larger than, equal in size to, or smaller than the areal radius of the corresponding photon sphere. Accordingly, $\alpha=1$ marks the threshold between net optical enlargement and contraction of the shadow relative to the photon sphere, a regime we term \textit{net-neutral lensing} in Table~\ref{Tab:Lensing_Regimes}.

A stronger scaling follows within GR. For the class of asymptotically flat, static, and spherically symmetric BHs satisfying the classical energy conditions on and exterior to the unstable photon sphere, the shadow-to-photon-sphere ratio obeys $\alpha\geq \sqrt{3}$ \cite{Hod:2013jhd,KumarWalia:2026hza}, with the Schwarzschild spacetime saturating the lower bound. $\alpha<\sqrt{3}$ therefore identifies spacetimes violating at least one of the assumptions entering this bound.

A few comments are in order. Firstly, the factor $\alpha$ quantifies the \textit{net} optical (or geometrical) scaling associated with mapping the photon sphere onto its apparent shadow at infinity. It is therefore distinct from the conventional lensing magnification of an extended source, which is defined through the Jacobian of the lens map. Secondly, as a global measure of this scaling, $\alpha$ does not characterize the local bending of light rays underlying the resulting magnification or demagnification. This motivates a complementary \textit{local} characterization of gravitational lensing. 

To this end, we characterize gravitational lensing locally as \textit{convex} or \textit{concave} according to whether light rays bend toward or away from the compact object, respectively. As a diagnostic of these behaviors, we employ the instantaneous radial curvature of the spatial projections of null geodesics. The interplay between inward and outward bending along critical null geodesics governs the optical mapping of the photon sphere onto the observer's image plane and, consequently, whether the asymptotic shadow is enlarged or contracted relative to the areal radius of the photon sphere.

Consider the regular static exterior region of an asymptotically flat, spherically symmetric compact object, and let $\gamma:x^\mu(\tau)$ be an affinely parametrized future–directed null geodesic. By spherical symmetry, the plane of propagation of light may be chosen, without loss of generality, as $\vartheta=\pi/2$. We equip its spatial projection $x^i(\tau)=(r(\tau),\varphi(\tau))$ with an auxiliary Euclidean reference metric $q_{ij}$:
\begin{equation}
    q_{ij}\,{\rm d}x^i\,{\rm d}x^j \equiv {\rm d}\ell_{\rm E}^2={\rm d} r^2 + r^2{\rm d}\varphi^2.
\end{equation}
This spatial projection is smoothly parameterized by its Euclidean arclength $\ell_{\rm E}$, such that $\dot{\ell}_{\rm E} \equiv {\rm d}\ell_{\rm E}/{\rm d}\tau > 0$. The chosen reference metric is anchored to the areal radius $r$ and asymptotically matches the spatial part of the spacetime metric in areal–radius coordinates.

Let $T^i \equiv dx^i/d\ell_{\rm E}$ be the unit tangent and $N^i$ be the oriented unit normal to the projected spatial trajectory. The curvature vector of the trajectory with respect to the reference geometry is defined by
\begin{equation}
    \boldsymbol{K}=K^i\,\partial_i, \quad K^i=T^{j}\,\nabla_j\,T^{i},
\end{equation}
where $\nabla_j$ is the Levi--Civita covariant derivative for $q_{ij}$. Since $q_{ij}T^iT^j=1$, metric compatibility implies $q_{ij}K^iT^j=0$ –– for a planar trajectory, the curvature vector $\boldsymbol{K}$ is everywhere normal to the projected trajectory and lies in the orbital plane. This allows to express curvature vector components as $K^i=\kappa_0\, N^i$, where $\kappa_0=q_{ij}\,K^i\,N^j$ is the signed curvature associated with the chosen orientation of $N^i$. If $\psi$ denotes the oriented instantaneous tangent bending angle [see Fig.~\ref{fig:Spatial_Curvature} in Appendix~\ref{Appendix-Curvature}], its accumulated change along the projected trajectory $\gamma$ is then given by the path integral of the signed curvature:
\begin{equation}
    \Delta \psi = \text{sgn}(\dot{\varphi})\fint_{\gamma} \kappa_0\, \rm d\ell_{\rm E},\label{Eq:Bending_Angle0}
\end{equation}
where $\text{sgn}(\dot{\varphi})= \text{sgn}(\xi)$. While $\kappa_0$ characterizes the local curvature of the trajectory, its sign alone does not distinguish between bending toward and away from the central object. To make this distinction, we introduce the projection of the curvature vector onto the inward radial unit vector $\boldsymbol{n}=-\partial_r$, pointing toward the central object,
\begin{equation}
    \kappa=q_{ij}\,K^i\,n^j=-K^r, \quad \kappa=\frac{r\dot{\varphi}}{\dot{\ell_{\rm E}}}\,\kappa_0.\label{Eq:Radial_Curvature}
\end{equation}
The radial curvature scalar $\kappa$ provides a pointwise diagnostic of the light bending direction: $\kappa>0$ ($\kappa<0$) infers that the curvature vector has radially inward (outward) component, leading to local bending of light rays toward (away from) the central object, whereas $\kappa=0$ indicates the vanishing radial curvature. We elaborate on this local characterization of gravitational lensing in Appendix~\ref{Appendix-Curvature}.

Unlike $\kappa_0$, whose sign depends on the orientation of the trajectory, $\kappa$ measures the inward radial component of $\boldsymbol{K}$ and is thus independent of the direction of propagation. $\kappa$ and $\kappa_0$ thus may not have the same sign [see Eq.~\ref{Eq:Radial_Curvature}]. For a non-geodesic planar curve, $\kappa_0=0$ always implies $\kappa=0$, but the reverse is not always true, except when $\dot{\varphi} \neq 0$. However, for geodesic curves, $\kappa=0$ implies $\kappa_0=0$ and vice versa. This follows because a light ray with $\dot{\varphi}=0$ propagates in the radial direction, and since the curvature vector is normal to the tangent vector of the trajectory, it therefore has no component in the radial direction, and thus $\kappa=0 \Rightarrow \kappa_0=0$. 

Moreover, using the relation between $\kappa$ and $\kappa_0$, the rate of change of bending angle can be determined from
\begin{equation}
    \frac{\rm d\, \Delta\psi}{\rm d\tau} = \text{sgn}(\dot{\varphi})\,\dot{\ell}_{\rm E}\,\kappa_0
    =\frac{\dot{\ell}_{\rm E}^{\,2}}{r\,|\dot{\varphi}|}\,\kappa .\label{Eq:Bending_Angle}
\end{equation}
The factor $\operatorname{sgn}(\dot{\varphi})$ was introduced in Eq.~\eqref{Eq:Bending_Angle0} to ensure that inward (outward) bending contributes positively (negatively) to the bending angle, independently of the azimuthal direction of propagation. This leads to a simple yet strong relation as follows. The sign of the radial curvature $\kappa$ thus determines both the local direction of light bending and the sign of the instantaneous bending rate, independently of the azimuthal direction of propagation:
\begin{equation}
    \begin{aligned}
        &\kappa > 0:\quad  \text{Inward bending}:\quad \frac{\rm d\, \Delta\psi}{\rm d\tau} > 0,\\
        &\kappa < 0:\quad  \text{Outward bending}:\quad \frac{\rm d\, \Delta\psi}{\rm d\tau} < 0.
    \end{aligned}
\end{equation}
Accordingly, instantaneously vanishing $\kappa_0$ (or $\kappa$) corresponds to a stationary bending angle, ${\rm d}\Delta\psi/{\rm d}\ell_{\rm E}={\rm d}\Delta\psi/{\rm d}\tau=0$. It marks a local extremum point only when $\kappa_0$ changes sign across it. Finally, once the areal-radius coordinate and Euclidean reference metric are fixed, $\kappa$ is coordinate-invariant; it remains, however, a curvature diagnostic relative to the reference geometry.

On any regular segment of the projected light ray trajectory, where $d\ell_{\rm E}/d\tau>0$, we use the radial curvature scalar $\kappa(\tau)$ as a local diagnostic to distinguish two qualitatively different lensing behaviors:
\begin{itemize}
    \item \textit{Convex lensing}: The projected trajectory exhibits strictly inward–pointing radial curvature throughout the lensing domain $\mathcal{D}$, i.e., $\kappa(\tau)>0$ for all $\tau\in\mathcal{D}$. The light ray therefore bends locally toward the central object at every point, and the accumulated bending angle increases strictly monotonically, ${\rm d}\Delta\psi/{\rm d}\tau >0$. With the normalization $\psi(\tau_i)=0$, the accumulated bending satisfies $\Delta\psi(\tau)>0$ for all $\tau>\tau_i$ within $\mathcal{D}$.
    
    \item \textit{Partial concave lensing}: The projected trajectory contains both inward– and outward–bending segments, i.e., there exist intervals $\mathcal{I}_{+},\mathcal{I}_{-}\subset\mathcal{D}$ of nonzero measures such that $\kappa(\tau)>0$ for all $\tau\in\mathcal{I}_{+}$ and $\kappa(\tau)<0$ for all $\tau\in\mathcal{I}_{-}$. Within the latter, the light ray bends locally away from the central object, contributing negatively to the accumulated bending angle, ${\rm d}\Delta\psi/{\rm d}\tau < 0$, and thereby exhibiting locally concave lensing. The accumulated bending angle thus evolves non-monotonically along the trajectory and may change sign when the accumulated inward and outward bending contributions cancel each other. For a scattering trajectory, the sign of the net deflection angle is determined by the relative magnitudes of these contributions.
\end{itemize}
This classification distinguishes the local geometrical behavior of light bending from its accumulated effect. Since $\Delta\psi(\tau)$ measures the accumulated change in the orientation of the tangent vector $\boldsymbol{T}(\tau)$ relative to its initial orientation $\boldsymbol{T}(\tau_i)$, its sign need not reflect the instantaneous direction of light bending. In particular, $\Delta\psi>0$ does not imply convex lensing throughout the trajectory, as the contribution from outward-bending segments may be outweighed by that from inward-bending segments. By contrast, $\kappa$ provides a pointwise diagnostic of light bending, revealing local geometrical features that are not captured by the accumulated bending angle.

The qualifier ``partial'' is essential here: it denotes a finite segment of locally outward bending along an otherwise conventional capture or scattering trajectory, rather than a globally concave optical behavior. In contrast, the term \textit{globally concave lensing} may be reserved for trajectories satisfying $\kappa(\tau)<0$ throughout the lensing domain. Within the adopted curvature diagnostic, this condition implies  $\Delta\psi(\tau)<0$ throughout the lensing domain, indicating persistent outward bending. Nevertheless, the BH model considered here admits certain captured light rays satisfying $\kappa(\tau)<0$ throughout their trajectory; see Appendix \ref{Appendix-Curvature}. 

For BHs, globally convex lensing along critical null geodesics is a sufficient but not necessary condition for $\alpha > 1$. Partial concave lensing does not preclude net optical enlargement ($\alpha > 1$), since the positive contribution from convex regions may outweigh the negative contribution from concave ones. Conversely, net optical contraction ($\alpha < 1$), or equivalently $R_{\rm Sh} < r_{\rm p}$, necessarily requires locally concave lensing along a finite segment of the critical trajectories away from the photon sphere. It is important to distinguish this net optical scaling from the accumulated bending angle: critical null geodesics asymptotically approaching the unstable photon sphere accumulate an unbounded bending angle, whereas $\alpha$ remains finite.

Using the differential geometry of planar curves, we establish a direct relation between the local radial curvature $\kappa$ and the asymptotic shadow radius $R_{\rm Sh}$. Consider an ingoing critical null geodesic with impact parameter $\xi_{\rm p}$ that asymptotically approaches the unstable photon sphere of areal radius $r_{\rm p}$, which determines the shadow boundary $R_{\rm Sh}$:
\begin{equation}
    R_{\rm Sh}^2 = r_{\rm p}^2 +  2\int_{r_{\rm p}}^{\infty}r^2\kappa(r;\xi_{\rm p})\,{\rm d}r. \label{Eq:Curvature-Shadow}
\end{equation}
Thus, the optical enlargement or contraction of the photon sphere is governed by the competition between the radially weighted inward- and outward-bending contributions along the critical trajectory. Exclusively convex lensing ($\kappa>0$) necessarily yields $R_{\rm Sh} > r_{\rm p}$, whereas optical contraction $R_{\rm Sh} < r_{\rm p}$ occurs if and only if the critical light rays undergo partial concave lensing ($\kappa < 0$) and the weighted outward-bending contribution exceeds the corresponding inward-bending contribution. An exact cancellation of these contributions yields $R_{\rm Sh} = r_{\rm p}$, despite the presence of gravitational light bending. Irrespective of the lensing behavior farther from the BH, the radial curvature of a critical trajectory approaches $\kappa(r_{\rm p};\xi_{\rm p})=1/r_{\rm p}>0$ as the trajectory asymptotically approaches the unstable photon sphere. By continuity, $R_{\rm Sh} \leq r_{\rm p}$ requires the existence of at least one finite interval outside the photon sphere over which $\kappa < 0$. However, $\kappa < 0$ along a segment of a critical null trajectory does not guarantee that $R_{\rm Sh} < r_{\rm p}$. The occurrence of partial concave gravitational lensing along critical null geodesics is therefore a necessary but not sufficient condition for optical contraction. Remarkably, a sufficiently strong outward-bending contribution can even reduce the asymptotic photon-capture cross section below the geometrical cross section of the event horizon. For Schwarzschild spacetime, the radial curvature reduces to
\begin{equation}
    \kappa_{\rm Schw}(r;\xi)
    =\frac{3M\xi^4}{(r^3+2M\xi^2)^2},
\end{equation}
which is strictly positive for all nonradial null geodesics at finite exterior radii, reflecting exclusively convex gravitational lensing. Substituting $r_{\rm p}=3M$ and $\xi_{\rm p}=3\sqrt{3}M$ into Eq.~\eqref{Eq:Curvature-Shadow} exactly recovers the Schwarzschild shadow radius $R_{\rm Sh}=3\sqrt{3}M$ and the conventional hierarchy $R_{\rm Sh}>r_{\rm p}>r_{\rm h}$.

To elucidate the distinction between convex and \textit{partial} concave lensing, we consider the Schwarzschild and JP BHs as representative examples. Despite sharing the same horizon radius, $r_{\rm h}=2M$, their distinct exterior geometries give rise to qualitatively different lensing behavior. This contrast is illustrated in Figs.~\ref{fig:Light_Beam}, \ref{fig:celestial_Sphere}, and \ref{fig:Lensing_Main_Figure} through a comparison of null geodesics, gravitationally lensed images of a celestial sphere surrounding each BH, and the evolution of the bending angle and radial curvature scalar along null trajectories.

Figure~\ref{fig:Light_Beam} illustrates the propagation of an initially parallel bundle of light rays with a circular transverse cross section of initial radius $R(\tau_i)$ (outlined in red). In Schwarzschild spacetime, gravitational focusing causes the bundle to converge toward the BH, progressively reducing its transverse radius until it reaches a caustic, beyond which it re-expands before crossing the horizon. In contrast, in the JP spacetime, the light rays initially bend away from the BH, causing the bundle's cross section to expand and thereby manifesting locally concave gravitational lensing. Sufficiently close to the BH, however, gravitational focusing reverses this trend, collapsing the bundle toward a caustic, beyond which it likewise re-expands before crossing the horizon. Unlike in Schwarzschild spacetime, light bending in the JP spacetime is non-monotonic, with light rays experiencing both concave and convex lensing along their trajectories.

To further illustrate this distinction, we construct the apparent image of a celestial sphere of radius $r=30M$ centered around the JP BH and compare it with that for the Schwarzschild BH of the same horizon size. The resulting images, as seen by an observer at $r=18M$ looking radially toward the BH, are presented in Fig.~\ref{fig:celestial_Sphere}. The celestial sphere is partitioned into four distinct color quadrants, with black lines of constant longitude and latitude tracing the lensing–induced distortions. In the Schwarzschild case (left), convex lensing produces a characteristic progressive accumulation of distorted longitude and latitude lines toward the shadow boundary, together with diagonally arranged lensed–images of the color quadrants. Concave lensing in the JP spacetime (right), however, gives rise to a qualitatively different image, featuring multiple inverted and compressed images of the color quadrants towards the image center. Moreover, the apparent size of the JP BH is significantly smaller than its corresponding Euclidean size.

This lensing behavior is further shown by the bending angle $\Delta \psi(\tau)$ and the radial curvature $\kappa(\tau)$ of the spatially projected null trajectories in the reference Euclidean space (cf. Fig.~\ref{fig:Lensing_Main_Figure}). For suitable values of deviation parameters, ingoing light rays with impact parameters $|\xi|<r_{\rm h} (=2M)$ can be scattered by the JP BH and reach a distant observer. By contrast, such rays would inevitably be captured by a Schwarzschild BH or even geometrically blocked by an opaque sphere of radius $r_{\rm h}$ in Euclidean space. 

In Schwarzschild spacetime, the instantaneous radial curvature is everywhere directed toward the BH ($\kappa>0$, by definition) and vanishes asymptotically. Consequently, the accumulated bending angle increases monotonically, remaining positive by convention, and gives rise to the standard convex lensing behavior. In the JP spacetime, by contrast, the radial curvature can change sign along a light ray, leading to a non-monotonic evolution of the accumulated bending angle. Along an initially ingoing ray, the radial curvature is initially negative, $\kappa(\tau)<0$, causing the projected trajectory to bend locally away from the BH and accumulate a negative bending angle, $\Delta\psi(\tau)<0$. As the ray penetrates deeper into the strong-field region, $\kappa(\tau)$ increases and vanishes at $\tau=\tau_0$, marking the transition from outward to inward bending, where $\Delta\psi(\tau)$ attains its negative minimum, corresponding to the local extremum accumulated outward bending. For $\tau>\tau_0$, the radial curvature becomes positive, $\kappa(\tau)>0$, and the tangent vector begins to turn toward the BH, even though the accumulated bending angle $\Delta\psi(\tau)$ remains negative until the inward bending compensates for the preceding outward bending. Consequently, $\Delta\psi(\tau)$ increases from its negative minimum, crosses zero, and subsequently becomes positive. At the zero crossing, $\Delta\psi(\tau)=0$, the tangent to the projected trajectory recovers its initial orientation, as the accumulated outward and inward bending contributions exactly cancel. The outgoing scattered ray exhibits a similar non-monotonic evolution of the radial curvature and the accumulated bending angle. This non-monotonic variation in radial curvature and bending angle is the distinctive feature of partial concave lensing, completely absent in the conventional convex lensing. Interestingly, for horizon-crossing ingoing rays with sufficiently small impact parameters, both $\kappa(\tau)$ and $\Delta\psi(\tau)$ remain negative throughout the entire trajectory; an example of globally concaved light rays.

Departures from conventional convex gravitational lensing have previously been explored in various gravitational settings, including cosmological underdensities \cite{Tomita:1990sk}, negative-mass compact objects and phenomenological repulsive lens models \cite{Izumi:2013tya,Cramer:1994qj,Kitamura:2013tya,Safonova:2001vz,Nakajima:2014nba}, wormholes \cite{Halla:2022xce,Shaikh:2017zfl}, Weyl-like scalar-tensor spacetimes \cite{Tsuneishi:2005um}, dark-energy-induced light deflection \cite{He:2017alg}, rotating and twisting spacetimes \cite{Gurtug:2020kwd}, and $(2+1)$-dimensional BHs in massive gravity \cite{Nakashi2019}. The present analysis, however, characterizes light bending locally in a four-dimensional, asymptotically flat BH spacetime with positive ADM mass.

One of the consequences of globally convex gravitational lensing is that it enlarges the apparent capture cross section of the BH, yielding the characteristic hierarchy $R_{\rm Sh}>r_{\rm p}>r_{\rm h}$. The inner shadow—the direct lensed image of the equatorial event horizon \cite{Chael:2021rjo}—likewise appears larger than its Euclidean counterpart (cf. Fig.~\ref{fig:Inner_Shadows}). By contrast, partial concave lensing in JP spacetimes can substantially reduce the BH capture cross section and even render the inner shadow smaller than its Euclidean counterpart.

Figure~\ref{fig:parameter_space} further shows the BH shadow radius $R_{\rm Sh}$ as a function of the deviation parameters $(\epsilon_2, \epsilon_3)$. Since the horizon radius is fixed at $r_{\rm h}=2M$, variations in the shadow size arise from changes in the photon sphere size and the amount of light bending, rather than a rescaling of the horizon. Distinct lensing regimes consequently emerge across the parameter space, and the Schwarzschild ordering among $r_{\rm h}, r_{\rm p},$ and $R_{\rm Sh}$ can be violated. In particular, within the adopted areal-radius coordinate convention, the shadow radius is no longer bounded from below by either the photon sphere or the horizon radius itself. The apparent shadow can shrink to the scale of the horizon and, in regimes of strong concave lensing, can even become smaller than the horizon itself, while the photon sphere remains outside the horizon. 

This non-uniqueness has an immediate observational consequence: the same measured shadow radius can arise from geometrically distinct spacetimes with qualitatively different lensing maps. For example, a fixed value of $R_{\rm Sh}$ may correspond to BHs satisfying either $R_{\rm Sh}>r_{\rm p}$ or $R_{\rm Sh}<r_{\rm p}$ (for e.g., see $R_{\rm Sh}=2.5M$ contour in Fig.~\ref{fig:parameter_space}). The BH images for this case are presented in Fig.~\ref{Fig:Shadow_Fixed_Photon_Sphere}. This reinforces that the shadow size alone does not uniquely determine the underlying BH geometry, and breaking this degeneracy requires additional observables.

From the parameter space shown in Fig.~\ref{fig:parameter_space}, we identify several potentially interesting lensing regimes and summarized them in Table~\ref{Tab:Lensing_Regimes}. The distinct lensing behaviors modify the mapping between the emitting region and the observer's screen, potentially giving rise to distinct image morphologies. In the following sections, we examine the characteristic features of these lensing regimes and their morphological signatures in JP BH images.


\section{Modeling black hole images in different accretion environment}\label{Sec:IV}
\begin{table*}[ht!]
\centering
\begin{threeparttable}
\setlength{\tabcolsep}{8pt}
\renewcommand{\arraystretch}{1.18}

\begin{tabular}{
S[table-format=2.2, round-mode=places, round-precision=2]
S[table-format=2.2, round-mode=places, round-precision=2]
S[table-format=2.3, round-mode=places, round-precision=2]
S[table-format=1.3, round-mode=places, round-precision=2]
S[table-format=2.3, round-mode=places, round-precision=2]
S[table-format=1.3, round-mode=places, round-precision=2]
S[table-format=2.3, round-mode=places, round-precision=2]
c
l
}
\toprule
${\epsilon_2}$ & ${\epsilon_3}$ & {$r_{\rm t}$} & {$r_{\rm p}$} & {$r_{\rm ISCO}$} & {$R_{\rm Sh}$} & {$R_{\rm E}$} & {Radial Ordering} & {Net Lensing regime} \\
\midrule

\multicolumn{9}{c}{
\textit{I. Distinct lensing regimes (Fig.~\ref{Fig:Shadow_Lensing_Types})}} \\[-1pt]
\cmidrule(lr){1-9}

0     & 0      & 0      & 3      & 6       & {3$\sqrt{3}$} & {3$\sqrt{3}$} & $R_{\rm Sh}>r_{\rm p}>r_{\rm h}$ & Optical enlargement  \\

0     & 65.394 & 4.0854 & 2.4495 & 8.1156  & 2.4495 & 4.0854 & $R_{\rm Sh}=r_{\rm p}>r_{\rm h}$ & Net-neutral    \\

5     & 63.88  & 5.3080 & 2.4571 & 10.4070 & 2.3000 & 5.3080 & $r_{\rm p}>R_{\rm Sh}>r_{\rm h}$ & Optical contraction \\

5     & 93.1   & 6.6446 & 2.4412 & 12.5627 & 2.0000 & 6.6446 & $r_{\rm p}>R_{\rm Sh}=r_{\rm h}$ & Optical contraction \\

5     & 186.2  & 9.6370 & 2.4217 & 17.6080 & 1.5000 & 9.6370 & $r_{\rm p}>r_{\rm h}>R_{\rm Sh}$ & Optical contraction \\

\addlinespace[3pt]
\multicolumn{9}{c}{
\textit{II. Fixed photon sphere and horizon radii but distinct shadow radii (Fig.~\ref{Fig:Shadow_Fixed_Photon_Sphere})}} \\[-1pt]
\cmidrule(lr){1-9}

0     & 28.17 & 0       & \textbf{2.51} & 3.9283  & 3.3389 & 3.3389 & $R_{\rm Sh}>r_{\rm p}>r_{\rm h}$ & Optical enlargement \\

14.55 & 25.52 & 6.3635  & \textbf{2.51} & 13.6037 & 2.5100 & 6.3635 & $R_{\rm Sh}=r_{\rm p}>r_{\rm h}$ & Net-neutral \\

33.77 & 22    & 15.3040 & \textbf{2.51} & 31.5140 & 2.0000 & 15.3040 & $r_{\rm p}>R_{\rm Sh}=r_{\rm h}$ & Optical contraction \\

74.75 & 14.48 & 35.4590 & \textbf{2.51} & 71.9230 & 1.5000 & 35.4590 & $r_{\rm p}>r_{\rm h}>R_{\rm Sh}$ & Optical contraction \\

\addlinespace[3pt]
\multicolumn{9}{c}{\textit{III. Fixed shadow and horizon radii but distinct photon sphere radius (Fig.~\ref{Fig:Shadow_Fixed_Shadow_Size})}} \\[-1pt]
\cmidrule(lr){1-9}

0     & 62.18 & 3.8828 & 2.4520 & 7.8469  & \textbf{2.50} & 3.8828 & $R_{\rm Sh}>r_{\rm p}>r_{\rm h}$ & Optical enlargement \\

12.5  & 31.2  & 5.8740 & 2.5000 & 12.4420 & \textbf{2.50} & 5.8734 & $R_{\rm Sh}=r_{\rm p}>r_{\rm h}$ & Net-neutral \\

18.96 & 15    & 7.7521 & 2.5290 & 16.6838 & \textbf{2.50} & 7.7521 & $r_{\rm p}>R_{\rm Sh}>r_{\rm h}$ & Optical contraction \\

24.86 & 0     & 9.9253 & 2.5582 & 21.3710 & \textbf{2.50} & 9.9253 & $r_{\rm p}>R_{\rm Sh}>r_{\rm h}$ & Optical contraction \\

\addlinespace[3pt]
\multicolumn{9}{c}{\textit{IV. Shadow size is the same as horizon (Fig.~\ref{Fig:Shadow_Horizon-Shadow_Same_Radii})}} \\[-1pt]
\cmidrule(lr){1-9}

0     & 105.35 & 5.9011  & 2.4311 & 10.9310 & \textbf{2.00} & 5.9011 & $r_{\rm p}>R_{\rm Sh}=r_{\rm h}$ & Optical contraction \\

42.49 & 0      & 19.0100 & 2.5352 & 39.2420 & \textbf{2.00} & 19.0100 & $r_{\rm p}>R_{\rm Sh}=r_{\rm h}$ & Optical contraction \\




\bottomrule
\end{tabular}
\caption{\justifying
Panels illustrating varieties of gravitational lensing regimes exhibited by JP BHs sharing the Schwarzschild horizon radius. In all JP spacetimes considered here, except for Schwarzschild spacetime, critical light rays connecting the exterior unstable photon sphere to a distant observer's screen undergo both locally convex and locally concave lensing. The combined effects of these lensing contributions give rise to distinct radial orderings of the shadow radius $R_{\rm Sh}$, photon sphere radius $r_{\rm p}$, and horizon radius $r_{\rm h}$. For instance, BHs with identical masses, horizon radii, and photon sphere radii can cast shadows of substantially different sizes, with either $R_{\rm Sh} > r_{\rm p}$ or $R_{\rm Sh} < r_{\rm p}$. The limiting case $R_{\rm Sh} = r_{\rm p}$ is here termed net-neutral lensing. In the extreme concave lensing regime, even $R_{\rm Sh}\leq r_{\rm h}$ is possible. Conversely, BHs with identical horizon and shadow radii can possess photon spheres of different radii, satisfying either $r_{\rm p}\leq R_{\rm Sh}$ or $r_{\rm p}>R_{\rm Sh}$. Images of the BHs in panel I for the accretion models introduced in Sec.~\ref{Sec:IV} are presented in Sec.~\ref{Sec:IV-models-comparision}, while those in panels II--IV for the RIAF model are discussed in Sec.~\ref{Sec:V}. Here, $r_{\rm t}$ and $r_{\rm ISCO}$ correspond to the radial turning point of the infalling plasma (see \S.~\ref{Sec:IV–infalling}) and the ISCO radius, respectively. The gravitationally lensed images of the photon sphere and the plasma turning surface define the shadow boundary at $R_{\rm Sh}$ and the emission ring at $R_{\rm E}$, respectively. All quantities are expressed in geometrized units.}
\label{Tab:Lensing_Regimes}
\end{threeparttable}
\end{table*}

To compare BH images under the effect of convex and partial concave lensing, we perform GRRT calculations for the Schwarzschild and JP BH models listed in panel–I of Table~\ref{Tab:Lensing_Regimes}, considering four accretion models: (i) a static, spherically symmetric plasma; (ii) a radially infalling, spherically symmetric plasma; (iii) a geometrically thin, optically thick Keplerian accretion disk; and (iv) a geometrically thick, optically thin RIAF. These analytic and semi–analytic models, with prescribed plasma geometries, dynamics, and emission properties, allow us to assess how spacetime geometry and accretion physics jointly shape the observed images.


To generate BH images, we employ a GRRT code \texttt{ipole} \cite{Moscibrodzka:2017lcu}, adapted to the JP spacetime. The code adopts a covariant ray-tracing scheme that accounts for the propagation of radiation along null geodesics in curved spacetime and its interaction with the emitting plasma. The null geodesic equations are numerically integrated backward from the observer's screen using a Runge--Kutta scheme, and the covariant radiative transfer equations are subsequently integrated along the resulting trajectories in the direction of photon propagation to construct the observed intensity maps. 

Neglecting scattering, the covariant radiative transfer equation along a light ray, parameterized by affine-parameter $\tau$, reads \cite{Younsi:2012ha}
\begin{equation}
    \frac{\rm d}{{\rm d} \tau}\left(\frac{I_\nu}{\nu^3}\right)=-(\alpha_{\nu}\nu) \left(\frac{I_\nu}{\nu^3}\right) + \left(\frac{j_{\nu}}{\nu^2}\right).\label{Eq:GRRT}
\end{equation}
All quantities enclosed in parentheses are Lorentz invariant, $I_{\nu}$ is the specific intensity of a ray, and $\alpha_\nu$ and $j_{\nu}$ are the absorption and emission coefficients, respectively, evaluated at the local photon frequency $\nu=-(k_{(\pm r,\, \pm\vartheta);\beta}\,u^{\beta})$ measured in the emitter rest frame, with $u^{\beta}$ denoting the emitter's four-velocity. Integrating Eq.~\eqref{Eq:GRRT} along each light ray from the emission region to the observer's screen yields the specific intensity distribution $I_{\nu_{\rm o}}(X,Y)$, which constitutes the BH image at the observing frequency $\nu_{\rm o}$.

This approach self-consistently incorporates gravitational lensing, gravitational redshift, Doppler effects, emission, and absorption. Similar numerical approaches have been employed in Refs.~\cite{Pu:2016eml,Pu:2022,Pu:2024}.  

Since the plasma four-velocity determines the photon frequency measured in the fluid rest frame, changing it affects Doppler boosting, relativistic beaming, synchrotron emission and absorption, radiative transfer, and observed intensity. For studies of parametrically deformed BHs, varying the plasma velocity prescription becomes particularly important because astrophysical uncertainties in the accretion dynamics may be degenerate with signatures of spacetime deviations. In the following subsections, we consider various accretion models with varying dynamics. 

\begin{figure*} [h!]
    \includegraphics[width=1\linewidth]{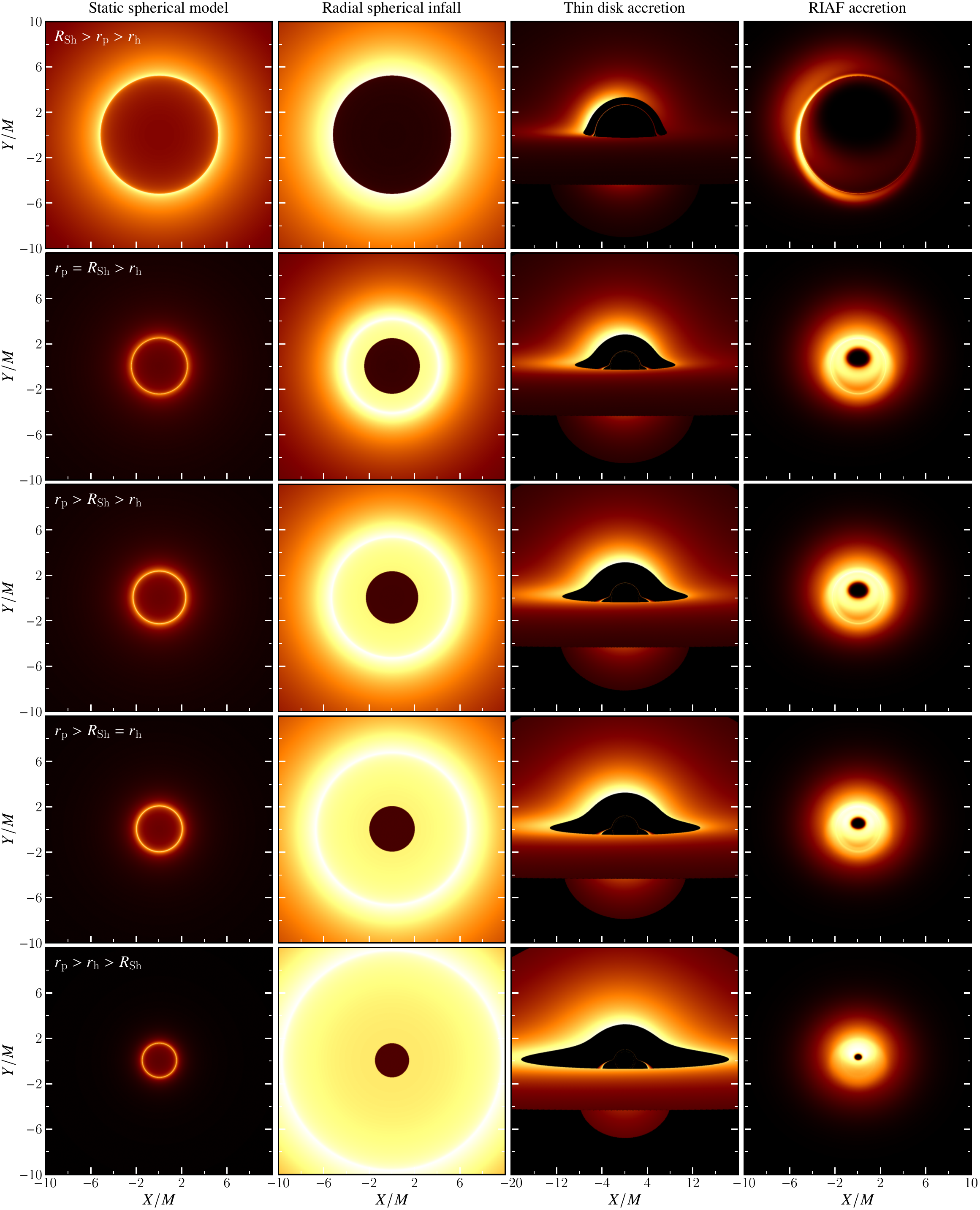}
    \caption{\justifying Shadow images of Schwarzschild and JP BHs illuminated under various emission medium (varying across columns), as discussed in Sections \ref{Sec:IV–hovering}--\ref{Sec:IV–riaf}. Each row corresponds to a representative BH spacetime exhibiting a distinct gravitational lensing regime, with the corresponding spacetime parameters and characteristic radii listed in the first panel of Table~\ref{Tab:Lensing_Regimes}, in the same top-to-bottom order. All BHs have horizon radius $r_{\rm h}=2M$; enabling a direct comparison of the lensing-induced changes in shadow morphology. The convex, net-neutral, and concave lensing regimes persist across all emission models, demonstrating their geometric origin. In particular, concave lensing substantially reduces the apparent shadow size, potentially rendering it smaller than the photon sphere and, in extreme cases, even smaller than the event horizon. The intensity in each image is independently normalized to its maximum value.}
    \label{Fig:Shadow_Lensing_Types}
\end{figure*}

\subsection{Hovering Sphere}\label{Sec:IV–hovering}
We first consider an idealized configuration in which the BH is surrounded by a ``hovering sphere'' of static, spherically symmetric plasma emitting isotropically in its rest frame \cite{Narayan:2019imo}. In the absence of bulk plasma motion, this model provides a clean diagnostic of the effects of gravitational lensing and redshift on image morphology before introducing more realistic accretion dynamics. The plasma extends from just outside the event horizon to $r_{\rm out}=200M$ and has a prescribed four-velocity $u^\mu=\sqrt{1/A}\,\delta^\mu_t$, satisfying $u^\mu u_\mu=-1$.

In the optically transparent limit, we neglect absorption and adopt a frequency-independent emissivity in the plasma rest frame with a radial power-law profile $j_\nu\propto r^{-2}$ \cite{Bambi:2013nla}. The observed specific intensity at frequency $\nu_{\rm o}$ is obtained by integrating the redshifted emissivity along each null geodesic \cite{Bambi:2013nla},
\begin{equation}
    I_{\nu_{\rm o}}(X, Y)=\int_{\rm ray} g^3 j_{\nu}\,{\rm d}\ell_{\rm prop},
    \label{eq:hovering_sphere_intensity}
\end{equation}
where ${\rm d}\ell_{\rm prop}$ is the infinitesimal path length measured in the plasma rest frame, and
\begin{equation}
    g\equiv\frac{\nu_{\rm o}}{\nu_{\rm e}} = \frac{(u_\mu k^\mu)|_{\infty}}
    {(u_\mu k^\mu)|_{\rm local}} = \sqrt{A(r)}\, ,
    \label{eq:redshift_hovering}
\end{equation}
is the gravitational frequency shift factor for a static emitter at $r$ and an observer at infinity. The adopted frequency-independent emissivity and absence of absorption render the image morphology independent of the observing frequency. The images thus encode the combined effects of gravitational lensing, gravitational redshift, and the prescribed radial emissivity profile, providing a baseline for assessing the role of plasma dynamics in subsequent models.

\subsection{Optically-Thin, Infalling Accretion}\label{Sec:IV–infalling}
We next consider a BH surrounded by an optically thin, spherically symmetric plasma undergoing radial free fall from rest at infinity, with four-velocity $u^{\mu}=\{1/A,\,u^r_{\rm ff}=-\sqrt{(1-A)/(AB)},\,0,\,0\}$. Radial free fall outside the horizon is permitted only where $A(r)\leq 1$. Depending on the JP deviation parameters, the infalling plasma may encounter an exterior turning point at $r=r_{\rm t}$, where $A(r_{\rm t})=1$ and hence $u^r_{\rm ff}=0$. In such cases, the turning point sets the inner boundary of the emitting plasma, and we assume the region $r_{\rm h}<r<r_{\rm t}$ to be devoid of emission. To isolate the effects of plasma motion, we retain the comoving emissivity prescription of the static plasma model and neglect absorption.  

\subsection{Thin Disk Model}\label{Sec:IV–disk}
We adopt a Novikov–Thorne–type \cite{Abramowicz:2011xu, Page:1974he} geometrically thin, optically thick accretion disk confined to the equatorial plane, extending from the innermost stable circular orbit (ISCO) to $r_{\rm out}=200M$ . The disk matter follows circular Keplerian geodesics with four-velocity
$u^{\mu}_{\rm K}=u_{\rm K}^{t}\Big\{1,\, 0,\, 0,\, \Omega_{\rm K}\Big\},$
where 
\begin{equation}
    u_{\rm K}^{t}=\frac{1}{\sqrt{A-r^2\Omega_{\rm K}^2}}, \quad \Omega_{\rm K}=\sqrt{\frac{A'}{2r}},
\end{equation}
and the corresponding specific energy and angular momentum are
\begin{equation}
    \mathcal{E}_{\rm K}=\frac{A}{\sqrt{A-r^2\Omega_{\rm K}^2}}, \quad \ell_{\rm K}=\frac{\Omega_{\rm K} r^2}{\sqrt{A-r^2\Omega_{\rm K}^2}}.\label{Eq:ISCO}
\end{equation}  
Electron number density profile and the temperature profile are taken from ref~\cite{Broderick:2010kx}. For a nearly edge-on inclination of $i=85^\circ$, relativistic Doppler boosting enhances the brightness of the approaching side relative to the receding side [cf.~Fig.~\ref{Fig:Shadow_Lensing_Types}]. This brightness asymmetry, however, is less pronounced for the JP BH considered here, reflecting the combined effects of orbital motion, gravitational redshift, and light bending. Neglecting the vertical disk structure, this simplified prescription facilitates a comparison of the geometric and kinematic imprints of the underlying spacetimes on the observed images.

\subsection{Phenomenological RIAF model}\label{Sec:IV–riaf}
The structure and radiative properties of BH accretion flows depend primarily on the mass accretion rate \cite{kato2008, Yuan:2014gma}. At relatively high accretion rates, efficient radiative cooling reduces thermal pressure support, resulting in geometrically thin, optically thick accretion disks. Conversely, at low accretion rates, the lower plasma density suppresses radiative cooling, causing a substantial fraction of the dissipated energy to be advected inward to the BH as thermal energy rather than radiated away, thereby sustaining hot, geometrically thick, and optically thin flows \cite{ich77,nar94,kato2008}. The low accretion rates inferred for the two primary EHT targets, M87$^{\star}$ and Sgr A$^{\star}$, thus motivate the use of RIAF models to describe their emission \cite{EventHorizonTelescope:2019dse,EventHorizonTelescope:2022wkp}.

We adopt the semi-analytic RIAF framework of Ref.~\cite{bro06}, subsequently developed and employed in Refs.~\cite{bro11,bro14,psa15,pu18, Pu:2022}, and perform GRRT calculation for the JP BHs with parameters motivated by observations of Sgr A$^{\star}$ \cite{EventHorizonTelescope:2022wkp}. The background metric (\ref{JP-Metric}) governs photon propagation and the plasma dynamics, while the RIAF model specify the plasma four-velocity, thermal electron density, electron temperature, and magnetic field. Together, these quantities determine the synchrotron emissivity, absorptivity, and resulting observed intensity.

The plasma dynamics are independently parameterized outside and inside the ISCO. Numerical simulations and analytic arguments suggest that, outside the ISCO, the plasma rotates at nearly Keplerian angular velocities while gradually drifting inward due to outward angular momentum transport \cite{Younsi:2021dxe}. We therefore model the flow at and outside the ISCO as sub-Keplerian rotation with radial drift,
\begin{equation}
    \left.u^{\mu}\right|_{r\,\geq\,r_{\rm ISCO}} = \{u^t,\, u^r=f_{\rm in}\,u^{r}_{\rm ff},\, 0,\, f_{\rm K}\,\Omega_{\rm K}\,u^{t}\},
\end{equation}
where $u^{r}_{\rm ff}$ is the radial component of the free-fall four-velocity, $\Omega_{\rm K}$ is the Keplerian angular speed, and $f_{\rm in},f_{\rm K}\in[0,1]$ independently regulate the radial drift and sub-Keplerian rotation, respectively. 

Inside the ISCO, the absence of stable circular timelike geodesics causes the accreting plasma to plunge toward the BH. When non-gravitational forces, including pressure gradients and magnetic and viscous stresses, are dynamically negligible, the plunging motion can be approximated by timelike geodesics with specific energy and angular momentum inherited from the circular orbit at the ISCO \cite{Penna:2011rw, Potter:2021vlg}. However, the magnetized and pressure-supported nature of RIAFs can induce significant departures from geodesic motion. To phenomenologically accommodate these uncertainties, the plasma motion inside the ISCO is usually modeled by interpolating between an ISCO-initialized plunging orbit, characterized by the specific energy \(\mathcal{E}_{\rm ISCO}\) and angular momentum \(\ell_{\rm ISCO}\) [see Eq.~(\ref{Eq:ISCO}) for $r=r_{\rm ISCO}$], and a zero-angular-momentum free-fall orbit [see Subsec.~\ref{Sec:IV–infalling}] \cite{Ozel:2021ayr}. The plasma four-velocity is then parameterized as
\begin{equation}
    \!\!\left.u^{\mu}\right|_{r\,<\,r_{\rm ISCO}} \!=\! \{u^t,\, u^r \!=\! \tilde{u}^r + f_{\rm in}\,(u^{r}_{\rm ff}-\tilde{u}^r),\, 0,\, f_{\rm K}\,\Omega_{\rm Pl}\,u^{t}\},
\end{equation}
where $\tilde{u}^r$ and $\Omega_{\rm Pl}$ are the radial and the angular velocities of the auxiliary plunging flow
\begin{equation}
\begin{aligned}
  \tilde{u}^r &=-\frac{1}{\sqrt{AB}}\sqrt{\mathcal{E}_{\rm ISCO}^2-A\left(1+\frac{\ell_{\rm ISCO}^2}{r^2}\right)}, \nonumber \\ 
  \Omega_{\rm Pl} &=\frac{A}{r^2}\frac{\ell_{\rm ISCO}}{\mathcal{E}_{\rm ISCO}}.
\end{aligned}
\end{equation}

This prescription describes matter on nearly circular Keplerian orbits with a small radial drift, interpolating between Keplerian ($f_{\rm in}=0$) and free-fall ($f_{\rm K}=0$) motion outside the ISCO, and between ISCO-initialized plunging ($f_{\rm in}=0, f_{\rm K}=1$) and free-fall ($f_{\rm in}=1, f_{\rm K}=0$) motion inside the ISCO, while ensuring continuity of the plasma four-velocity across the ISCO. Throughout the flow, we set $u^\vartheta=0$, $f_{\rm in}=0.5, f_{\rm K}=0.5$ and determine $u^t$ from the normalization condition $u^\mu u_\mu=-1$.
 
Following Ref.~\cite{Pu:2022}, we model the thermal electron number density, $n_e$, and electron temperature, $T_e$, using radial power laws, with a Gaussian vertical profile for the electron density:
\begin{eqnarray}
n_{e}   &=& n^{0}_{e,\rm th}\,\left(\frac{r}{r_{\rm g}}\right)^{-\alpha} \exp\!\left(-\frac{z^{2}}{2h^2\rho^{2}}\right)\;, \label{eq:p1} \\
T_{e}   &=& T_{e}^{0}\,\left(\frac{r}{r_{\rm g}}\right)^{-\gamma}\;, \label{eq:p2}
\end{eqnarray}
where $r_{\rm g}= G M/c^2$ is the gravitational radius, $z \equiv r\cos\vartheta$ and $\rho \equiv r\sin\vartheta$, are the vertical and cylindrical radial coordinate, respectively, and dimensionless parameter $h$ controls the vertical thickness of the flow, with physical thickness $H=h\rho$. Throughout, we adopt $h=0.5$ as representative of a geometrically thick flow and assume a purely toroidal magnetic field in the plasma comoving frame. 

To reproduce the observed properties of Sgr A* in \cite{bro06}, we adopt $\alpha=1.1$, $\gamma=0.84$, $n^{0}_{e,\rm th}=8\times10^{6}\,{\rm cm}^{-3}$, and $T_e^{0}=1.7\times10^{11}\,{\rm K}$. We set the observing frequency to $\nu=230\,{\rm GHz}$, the viewing inclination to $i=45^\circ$, the BH mass to $M=4.3\times10^6 M_\odot$, and the source distance to $D=8.3\,{\rm kpc}$. Synthetic images are computed on a $1200\times1200$ pixel grid spanning a field of view of $120\times120\,\mu{\rm as}^2$. By varying only the JP spacetime deviation parameters $(\epsilon_2,\epsilon_3)$ while keeping all other parameters fixed, we isolate the effects of spacetime deformations on the resulting images.

\subsection{Comparison of Imaging Features}\label{Sec:IV-models-comparision}
Having characterized convex and concave gravitational lensing, we now investigate their observational imprints on the images of JP and Schwarzschild BHs. Specifically, we examine how the distinct strong-field lensing regimes identified in the first panel of Table~\ref{Tab:Lensing_Regimes} manifest in BH images, and how their signatures persist, change, or become obscured across different accretion models discussed in \S.~\ref{Sec:IV–hovering}--\ref{Sec:IV–riaf}. Comparing resulting images, presented in Fig.~\ref{Fig:Shadow_Lensing_Types}, allow us to assess the robustness of gravitational lensing signatures against varying plasma dynamics and radiative transfer.

Although the deviation parameters $(\epsilon_2,\epsilon_3)$ leave the horizon size unchanged, they qualitatively alter the bending of light rays [see Figs.~\ref{fig:Light_Beam} and \ref{fig:Lensing_Main_Figure}], leading to substantial changes in the apparent size and intensity distribution of BH images for a fixed accretion and emission prescription. For spherically symmetric emission, radial infall produces a stronger intensity contrast between the shadow interior and its surroundings than the static hovering model owing to additional Doppler effects. Unlike in the Schwarzschild spacetime, however, matter falling radially from rest at infinity ($\mathcal{E}=1$) in the JP spacetime may encounter a turning point at $r=r_{\rm t}$, where $u^r_{\rm ff}=0$, depending on $(\epsilon_2,\epsilon_3)$. The turning point then imposes a natural inner cutoff on the emission region in the radial infall model, giving rise to an additional emission ring exterior to the shadow [see the second column of Fig.~\ref{Fig:Shadow_Lensing_Types}]. The geometric shadow size, nevertheless, remains determined by the critical impact parameter associated with the unstable photon sphere. A similar outer emission ring arises in the Schwarzschild spacetime when an inner emission cutoff is imposed by hand \cite{Narayan:2019imo}. The dependence of both the shadow and emission-ring sizes on the deviation parameters may thus bias BH mass estimates inferred from EHT images using Schwarzschild or Kerr-based calibrations.

The ISCO radius depends sensitively on the JP deviation parameters, thereby shaping the image morphology of geometrically thin disk models [see the third column of Fig.~\ref{Fig:Shadow_Lensing_Types}]. Although disk emission terminates at $r_{\rm ISCO}$, photons emitted at larger radii can undergo strong gravitational lensing, winding around the BH near the unstable photon sphere before reaching the observer. These higher-order lensed contributions produce narrow emission features near the critical curve in the images despite the absence of emission inside the ISCO. A notable feature of concave lensing is the reduced azimuthal brightness asymmetry in the JP BH images relative to their Schwarzschild counterparts, in which the asymmetry arises primarily from relativistic Doppler boosting of the orbiting plasma. The JP deviation parameters also modify the orbital velocities, gravitational redshift, and ISCO location, all of which affect the observed brightness asymmetry. A similar suppression is evident in the images of geometrically thick RIAFs.

The RIAF synchrotron images at the EHT observing frequency of $230\,{\rm GHz}$ are shown in the rightmost column of  Fig.~\ref{Fig:Shadow_Lensing_Types}. At this frequency, the RIAF around the Schwarzschild BH is predominantly optically thin, although differential Doppler shifts lead to an azimuthally asymmetric optical depth, with the approaching side being relatively more opaque. In contrast, the RIAFs around the JP BHs considered here exhibit sufficiently large optical depths to partially obscure the central shadow.

Partial concave lensing in JP spacetimes can substantially reduce the geometric shadow size and alter the image morphology across different accretion models. Horizon-scale BH images may thus provide a probe of departures from Schwarzschild lensing, provided that the underlying accretion dynamics and emission properties are sufficiently constrained.

\section{Concave gravitational lensing in RIAF images}\label{Sec:V}

\begin{figure*}
    \includegraphics[width=1\linewidth]{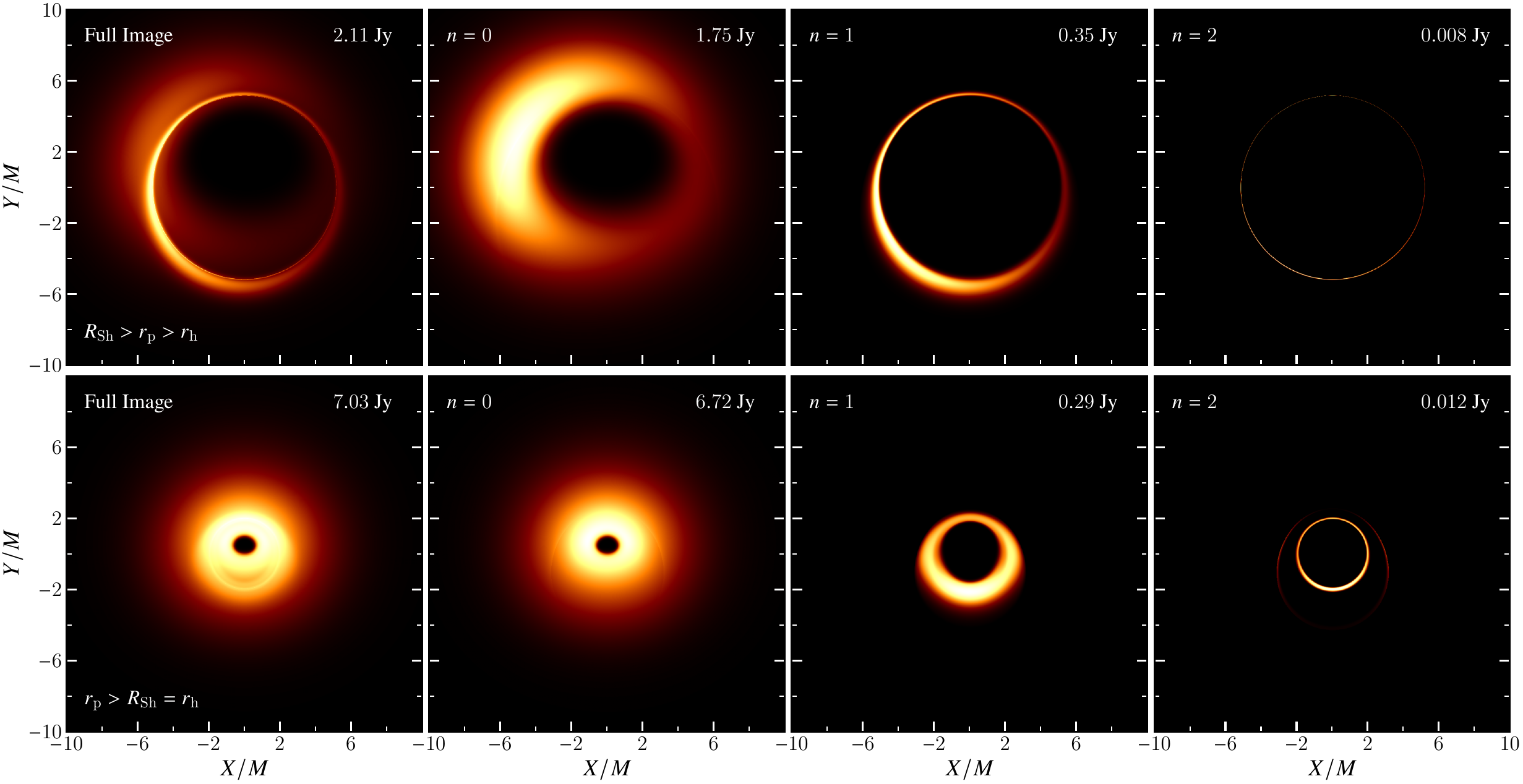}
    \caption{\justifying Decomposition of the total observed intensity image (left column) into the direct image ($n=0$) and the first two photon rings ($n=1,2$) for the Schwarzschild BH (top row) with $R_{\rm Sh}>r_{\rm p}>r_{\rm h}$, and JP BH (bottom row) with $r_{\rm p}>R_{\rm Sh}=r_{\rm h}$. These BHs correspond to the lensing configurations illustrated in Fig.~\ref{Fig:Shadow_Lensing_Types} and to the first and fourth BH models, respectively, listed in the first panel of Table.~\ref{Tab:Lensing_Regimes}. For identical RIAF model parameters, the JP BH produces a higher total intensity and broader photon rings than its Schwarzschild counterpart. Each panel is independently normalized to its peak intensity, with the integrated flux indicated in the upper-right corner.}
    \label{Fig:Shadow_Photon_Ring}
\end{figure*}
\begin{figure*}
    \includegraphics[width=1\linewidth]{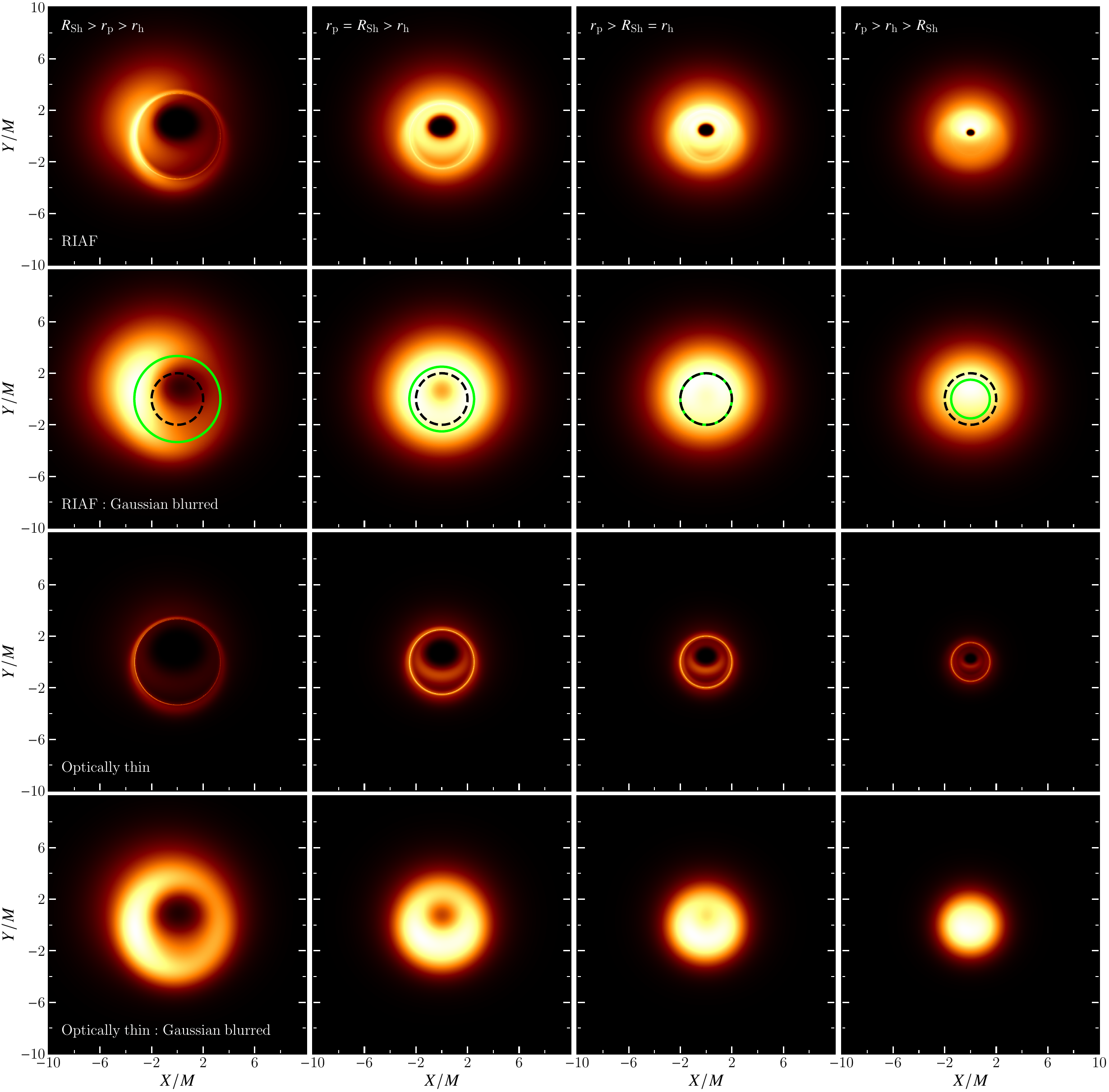}
    \caption{\justifying Shadow images of JP BHs (models varying from left to right) in the RIAF model for the parameter configurations listed in the second panel of Table~\ref{Tab:Lensing_Regimes}, in the same top-to-bottom order. Despite having identical horizon radii, $r_{\rm h}=2M$, and photon sphere radii, $r_{\rm p}=2.51M$, the BHs exhibit markedly different shadow sizes, with $R_{\rm Sh}\geq r_{\rm p}$ or $R_{\rm Sh}<r_{\rm p}$ or even $R_{\rm Sh}<r_{\rm h}$, highlighting the role of gravitational lensing in determining shadows. The green circles and the black dashed circles mark the theoretically predicted critical curves (shadow boundaries) and the BH event horizon, respectively. The top row presents the intrinsic RIAF images at the EHT observing frequency of 230 GHz; the middle row shows the corresponding images convolved with a circular Gaussian beam of FWHM of $20\,\mu\mathrm{as}$, representative of the nominal EHT angular resolution; and the bottom two rows displays the corresponding optically thin (transparent) images. At this angular resolution, strong concave gravitational lensing can cause the emission to appear as a bright, unresolved feature, obscuring the shadow and washing out the central intensity depression. The intensity in each image is independently normalized to its maximum value.
    }
    \label{Fig:Shadow_Fixed_Photon_Sphere}
\end{figure*}
Among the accretion models considered in \S \ref{Sec:IV}, RIAFs are particularly relevant to the horizon-scale emission from Sgr~A$^{\star}$. Here, we investigate in greater detail how departures from conventional convex gravitational lensing manifest in the synchrotron images of RIAFs around JP BHs. Using the representative spacetime configurations listed in Table~\ref{Tab:Lensing_Regimes}, we examine the properties of individual photon subrings, the observable consequences of optical contraction, and the imaging degeneracies arising across qualitatively distinct gravitational lensing regimes.

Light rays making multiple loops around the BH, before escaping to the observer, produce higher-order lensed images of the BH, collectively referred to as the photon ring \cite{Gralla:2019xty}. The decomposition of the RIAF images into direct emission and successive photon subrings is illustrated in Fig.~\ref{Fig:Shadow_Photon_Ring}. The flux contribution of successive subrings decreases approximately exponentially with the image order $n$ representing the number of windings of light rays around the BH \cite{Gralla:2019drh, Johnson:2019ljv}. For the models considered here, the $n=2$ subring contributes approximately $\sim 0.1$--$0.3\%$ of the total image flux. For a fixed RIAF model, photon rings of JP BHs are smaller, broader, brighter, and exhibit weaker azimuthal brightness variations than their Schwarzschild counterparts. Concave lensing contributes to these morphological differences: A finite emission region is mapped to a comparatively smaller region on the observer's image plane (cf. Fig.~\ref{fig:Light_Beam}). The interplay between this geometric effect, frequency shifts, and radiative transfer ultimately determines the observed image morphology.

As listed in panel–II of Table~\ref{Tab:Lensing_Regimes}, BHs with identical ADM mass $M$, horizon radius $r_{\rm h}=2M$, and photon sphere radius $r_{\rm p}$ ($r_{\rm p}=2.51M$ considered here) can nevertheless cast shadows of markedly different sizes. This diversity in shadow sizes arises from differences in how gravitational lensing maps a photon sphere of fixed radius onto the distant observer's image plane. In contrast to the conventional convex lensing in Schwarzschild spacetime, sufficiently strong partial concave lensing can produce shadows smaller than the photon sphere and even the event horizon (see Fig.~\ref{Fig:Shadow_Fixed_Photon_Sphere}). Neglecting absorption by setting $\alpha_\nu=0$, we further computed and presented the optically transparent images. As in conventional convex lensing spacetimes \cite{Younsi:2021dxe}, the optically transparent images exhibit a pronounced brightness enhancement near the critical curve, owing to the logarithmic divergence in the optical path length of near-critical light rays through the emitting plasma. While the Schwarzschild BH exhibits a pronounced crescent-like image, JP BHs in the strong concave lensing regime exhibit a reduced brightness asymmetry between the approaching and receding sides of the accretion flow, yielding nearly symmetric images. 

Convolving the images with a circular Gaussian beam of FWHM $20\,\mu\mathrm{as}$, comparable to the nominal angular resolution of the EHT, further washes out the central brightness depression. For sufficiently strong partial concave lensing, the geometric shadow becomes so small that its associated central brightness depression is washed out at the nominal angular resolution of the EHT, leaving an apparently centrally concentrated emission feature despite the presence of an event horizon and an exterior unstable photon sphere. Thus, the absence of a resolved central brightness depression need not imply the absence of an event horizon or an exterior unstable photon sphere, but may instead reflect the combined effects of concave gravitational lensing and finite instrumental resolution.

\begin{figure*}
    \includegraphics[width=1\linewidth]{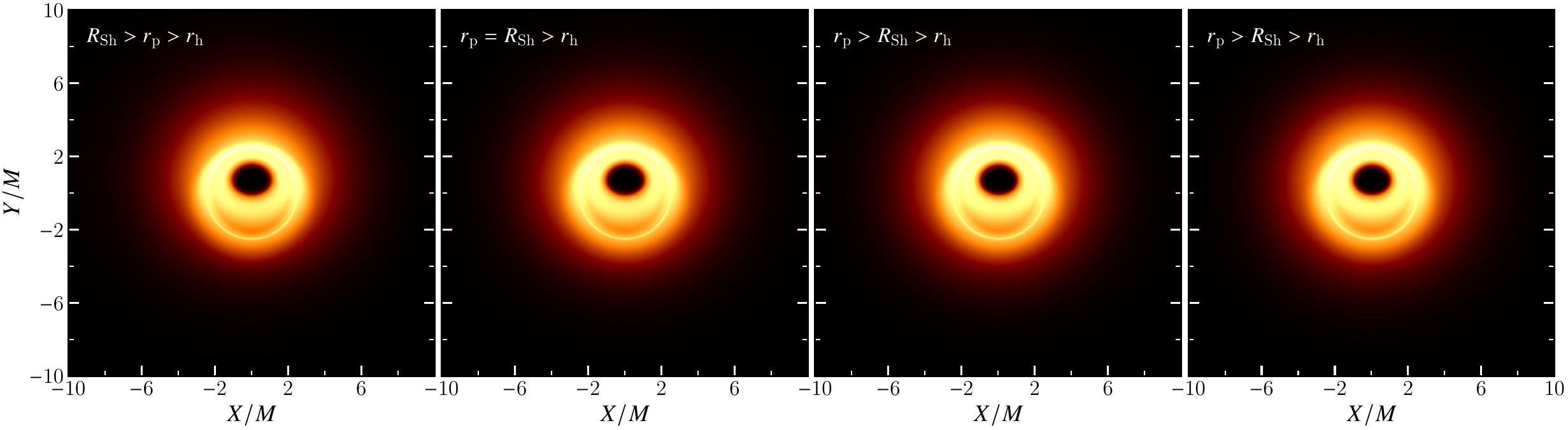}
    \caption{\justifying Shadow images of JP BHs in the RIAF model for the parameter configurations listed in the third panel of Table~\ref{Tab:Lensing_Regimes}, arranged from left to right in the same order as listed from top to bottom in the table. Despite having identical horizon radii, $r_{\rm h}=2M$, and shadow radii, $R_{\rm Sh}=2.50M$, the BH models exhibit different photon sphere radii, $r_{\rm p}$, across the panels. These configurations demonstrate that distinct photon sphere geometries can produce identical shadow sizes, revealing a degeneracy between the photon sphere radius and the apparent shadow radius. Thus, the shadow size alone does not uniquely constrain the underlying spacetime geometry.}
    \label{Fig:Shadow_Fixed_Shadow_Size}
\end{figure*}

\begin{figure}
    \includegraphics[width=1\linewidth]{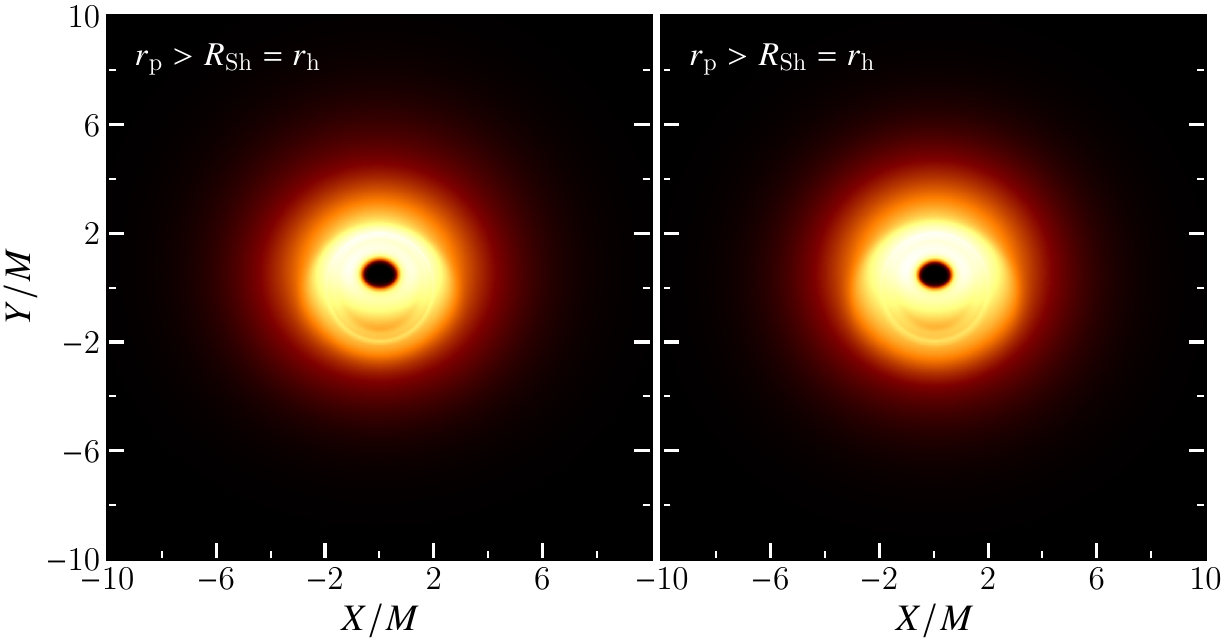}
    \caption{\justifying Concave lensing can produce a BH shadow identical in size to its horizon, even when the unstable photon sphere lies outside the horizon. RIAF images of JP BHs, arranged from left to right in the same order as listed from top to bottom in the fourth panel of Table~\ref{Tab:Lensing_Regimes}), illustrate this striking shadow--horizon degeneracy, $R_{\rm Sh}=r_{\rm h}$. Although the light trajectories remain curved (see Fig.~\ref{fig:Lensing_Main_Figure}), the competing contributions of convex and concave lensing to the net deflection angle are such that the apparent size of the shadow equals that of the BH horizon. As shown in Fig.~\ref{fig:parameter_space}, this lensing regime is realized across a broad range of JP BHs.}
    \label{Fig:Shadow_Horizon-Shadow_Same_Radii}
\end{figure}

Conversely, concave lensing introduces a previously unexplored shadow-size degeneracy among BH spacetimes. As illustrated in panel III of Table~\ref{Tab:Lensing_Regimes}, BHs with identical ADM mass $M$, horizon radius $r_{\rm h}=2M$, and shadow radius $R_{\rm Sh}$ can possess different photon sphere radii, such that the same shadow size results from either optical magnification ($R_{\rm Sh}\geq r_{\rm p}>r_{\rm h}$) or optical contraction ($r_{\rm p}>R_{\rm Sh}\geq r_{\rm h}$) of the photon sphere. Figure~\ref{Fig:Shadow_Fixed_Shadow_Size} demonstrates this degeneracy through remarkably similar RIAF images of geometrically distinct BHs sharing the same shadow radius $R_{\rm Sh}=2.50M$. More strikingly, partial concave lensing can reduce the shadow radius to the areal radius of the event horizon, $R_{\rm Sh}=r_{\rm h}$, despite the photon sphere lying outside it, as illustrated in Fig.~\ref{Fig:Shadow_Horizon-Shadow_Same_Radii} for $R_{\rm Sh}=2.0M$. Although this equality might superficially suggest the absence of lensing-induced magnification --- \textit{the gravitationally lensed image is of the same size as the object} --- it does not imply the absence of gravitational light bending. Rather, it reflects a nontrivial optical mapping in which partial concave lensing reduces the shadow radius to the areal radius of the event horizon, despite the presence of an exterior photon sphere. Since gravitational lensing need not preserve the radial hierarchy among $r_{\rm h}$, $r_{\rm p}$, and $R_{\rm Sh}$, independent measurements of BH mass, shadow size, and image morphology may fail to distinguish geometrically distinct BHs. Breaking this degeneracy may require additional observables sensitive to the lensing map beyond the shadow boundary, such as lensing magnification and time-domain observables. We leave such investigations to future work.

\begin{figure}
    \includegraphics[width=1\linewidth]{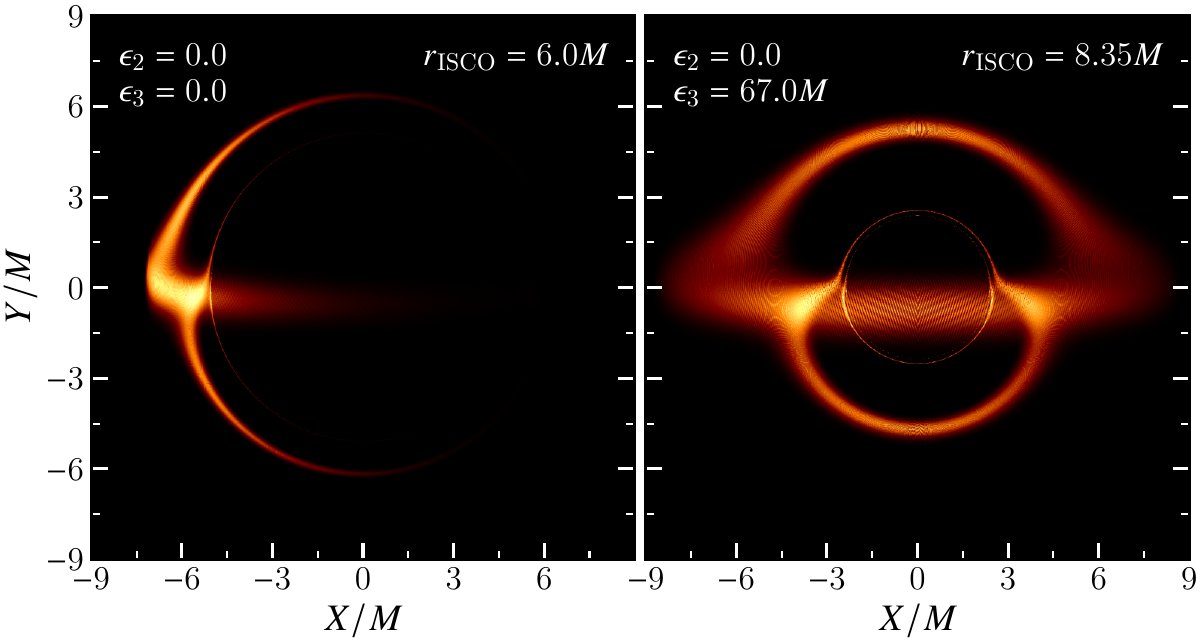}
    \caption{\justifying Comparison of time-averaged images of a hot spot orbiting at the ISCO around Schwarzschild (left) and JP (right) BHs. The Schwarzschild image exhibits a strongly asymmetric, Doppler-brightened crescent, whereas the JP image develops a nearly vertically symmetric, double-arc structure with enhanced emission on both sides. This pronounced morphological difference highlights the redistribution of lensed emission in the JP spacetime, despite the larger orbital radius.}
    \label{Fig:Hot_Spot_Image}
\end{figure}

The imaging signatures of concave lensing extend to emission near the ISCO. Figure~\ref{Fig:Hot_Spot_Image} compares time-averaged images of a point-like emitter orbiting at the ISCO in Schwarzschild and JP spacetimes. The JP images exhibit substantially weaker brightness asymmetry between the approaching and receding sides of the orbit. This asymmetry is governed not only by relativistic Doppler boosting and gravitational redshift but also by the differential lensing magnification of emission from different orbital phases. Consequently, reduced brightness asymmetry need not imply slower orbital motion or a lower viewing inclination. This introduces a potential geometry--kinematics degeneracy in hot-spot imaging, whereby departures from conventional convex lensing may bias inferences of orbital velocity and viewing inclination under the assumption of a Schwarzschild spacetime.



\section{Summary}\label{Sec:VI}

Gravitational lensing by Schwarzschild BHs is exclusively convex, with nonradial light rays bending locally toward the BH. This behavior underlies the familiar hierarchy $R_{\rm Sh} > r_{\rm p} > r_{\rm h}$ among the asymptotic shadow radius, the areal radius of the unstable photon sphere, and the event horizon radius. In this work, we demonstrate that neither exclusively convex lensing nor this hierarchy is a universal property of BH spacetimes.

Using the static Johannsen--Psaltis (JP) family of parametrized BH spacetimes (\ref{JP-Metric}), we investigate strong-field gravitational lensing beyond the conventional convex regime while retaining the Schwarzschild values of the ADM mass and horizon radius. We develop a local characterization of gravitational light bending in terms of the inward radial curvature $\kappa$ of spatially projected null geodesics in an areal-radius-anchored Euclidean reference geometry. Its sign distinguishes locally convex ($\kappa>0$) from locally concave ($\kappa<0$) lensing, corresponding to light bending toward and away from the BH, respectively. Unlike in Schwarzschild spacetime, light rays in JP spacetimes can undergo both inward and outward bending along finite segments of their trajectories, a phenomenon we term \textit{partial concave gravitational lensing}. Importantly, locally concave lensing can occur even along trajectories exhibiting positive net angular deflection.

As anticipated, the relative strengths of inward- and outward-bending contributions along critical null geodesics determine whether the photon sphere is optically magnified or contracted. We establish an exact geometrical relation between the radially weighted local radial curvature $\kappa$, whose sign characterizes the local sense of light bending, and the asymptotic shadow size $R_{\rm Sh}$. Since critical trajectories necessarily bend inward sufficiently close to the photon sphere, partial concave lensing is a necessary, but not sufficient, condition for optical contraction.

Sufficiently strong partial concave lensing can reverse the conventional optical mapping of an exterior unstable photon sphere, yielding the unconventional hierarchies $r_{\rm p}\geq R_{\rm Sh}>r_{\rm h}$ or $r_{\rm p}>r_{\rm h}\geq R_{\rm Sh}$. Thus, the existence of an exterior unstable photon sphere does not guarantee a shadow larger than either the photon sphere or the event horizon. Remarkably, the asymptotic photon-capture cross section of a BH can be smaller than the geometrical cross section of its event horizon. Partial concave lensing is a necessary, though not sufficient, condition for such optical contraction.

These unconventional lensing regimes introduce additional geometric degeneracies into the interpretation of BH shadows. BHs with identical masses, horizon radii, and photon sphere radii can exhibit substantially different shadow sizes. Conversely, BHs with identical masses, horizon radii, and shadow sizes can possess different photon sphere radii and belong to qualitatively distinct lensing regimes, with the same shadow size $R_{\rm Sh}$ arising from either optical magnification or contraction of the photon sphere, $R_{\rm Sh} > r_{\rm p}$ or $R_{\rm Sh} \leq r_{\rm p}$. Shadow-size degeneracy, therefore, does not imply geometric or lensing degeneracy.

Beyond the geometric shadow, we investigate the imaging manifestations of these regimes across several accretion and emission models. Departures from Schwarzschild geometry modify both photon propagation and accretion dynamics, giving rise to additional emission rings associated with radial turning points of freely falling matter, shifts in the ISCO radius, changes in photon-ring morphology, and reduced azimuthal brightness asymmetry. In particular, a substantially smaller geometric shadow need not be accompanied by a correspondingly smaller emission ring. For sufficiently strong partial concave lensing, the central brightness depression can become unresolved at the nominal angular resolution of the EHT, yielding an apparently centrally concentrated image despite the presence of an event horizon and an exterior unstable photon sphere.

Our findings have direct implications for horizon-scale tests of the Kerr hypothesis. The inference of BH parameters from observed emission-ring sizes relies on a calibration that depends on both the spacetime geometry and the emission properties. Once departures from Kerr geometry are admitted, neither the shadow size nor the emission-ring size provides a model-independent measure of the horizon scale or the BH mass-to-distance ratio. Likewise, the absence of a resolved central brightness depression need not imply the absence of an event horizon. Breaking these degeneracies may require complementary observables sensitive to the lensing map beyond the shadow boundary, including differential lensing magnification, higher-order images, and time-domain signatures.

More broadly, this work establishes that strong-field gravitational lensing by BHs need not be exclusively attractive in the sense of local light bending, and that the optical appearance of a BH need not preserve the radial hierarchy of its underlying geometry. Gravitational lensing can optically contract, rather than magnify, the exterior unstable photon sphere, reducing the asymptotic shadow below the physical scale of the event horizon in strong concave lensing limits. Consequently, interpreting horizon-scale observations requires understanding not only the characteristic radii of the underlying spacetime but also the gravitational lensing map that connects them to observable image features. Quantifying the observational distinguishability of these lensing regimes with current and future VLBI measurements remains an important direction for future investigations.



\emph{Acknowledgments---} RKW acknowledges support from the Royal Society through the Newton International Fellowship (Award No.\~NIF\textbackslash R1\textbackslash 251731). RKW also thanks the ASIAA, Taiwan, for hospitality during the visit in which this project was conceived.

\appendix
\section{Does Light Bend Toward or Away From the BH?} \label{Appendix-Curvature}
In a static spacetime, Fermat's principle implies that the spatial projections of null geodesics of the spacetime metric $g_{\mu\nu}$ are (spatial) geodesics of the associated codimension-one optical (Fermat) metric $g_{ij}^{\rm op}$ \cite{Weyl:1917rtf}. By the spherical symmetry, null geodesics in the spacetime described by Eq.~\eqref{JP-Metric} can be confined, without loss of generality, to the equatorial plane $\vartheta=\pi/2$, on which the optical metric reduces to \cite{1988GReGr..20.1173A,Gibbons:2008rj}
\begin{equation}
    {\rm d}t^2\equiv g^{\rm op}_{ij}\,{\rm d}x^i\, {\rm d}x^j=\frac{B}{A}{\rm d}r^2 + \frac{r^2}{A}{\rm d}\varphi^2,
\end{equation}
where $x^i=(r,\varphi)$. Spatial trajectories of null geodesics are thus intrinsically ``straight'' in the curved optical geometry, with vanishing geodesic curvature, $\kappa^{\rm op}=0$. Relative to a flat reference geometry, however, these spatial trajectories are generally non-geodesic curves with non-vanishing curvature.  

To this end, we characterize the bending of light with respect to an auxiliary Euclidean reference metric $q\_{ij}$, whose radial coordinate is identified with the geometrically defined areal radius of the background spacetime:
\begin{equation}
    {\rm d}\ell_{\rm E}^2 \equiv q_{ij}\,{\rm d}x^i\, {\rm d}x^j = {\rm d}r^2 + r^2\,{\rm d}\varphi^2.\label{Eq:Euclidean}
\end{equation}
Let $x^{\mu}(\tau)$ be an affinely parameterized null geodesic of $g_{\mu\nu}$, whose spatial projection $(r(\tau), \varphi(\tau))$ defines a curve ${\mathbf x} \mapsto r(\varphi)$ in the Euclidean reference geometry. The Euclidean arclength $\ell_{\rm E}$, which parametrizes this projected curve, satisfies
\begin{equation}
\frac{\rm d \ell_{\rm E}}{\rm d \tau} \equiv \dot{\ell_{\rm E}} 
        = \sqrt{\dot{r}^2 + r^2 \dot{\varphi}^2},\quad 
          \left|\frac{\rm d \ell_{\rm E}}{\rm d \varphi}\right| 
        = \sqrt{r^2 + r'^2},
\end{equation}
where overdots and primes denote derivatives with respect to $\tau$ and $\varphi$, respectively, and the latter relation holds for nonradial rays ($\dot{\varphi}\neq0$). We quantify the local bending of a light ray (following null geodesic of $g_{\mu\nu}$) toward or away from the BH by the signed radial curvature of this projected curve with respect to $q_{ij}$.

\begin{figure}
    \centering
    \includegraphics[width=1\linewidth]{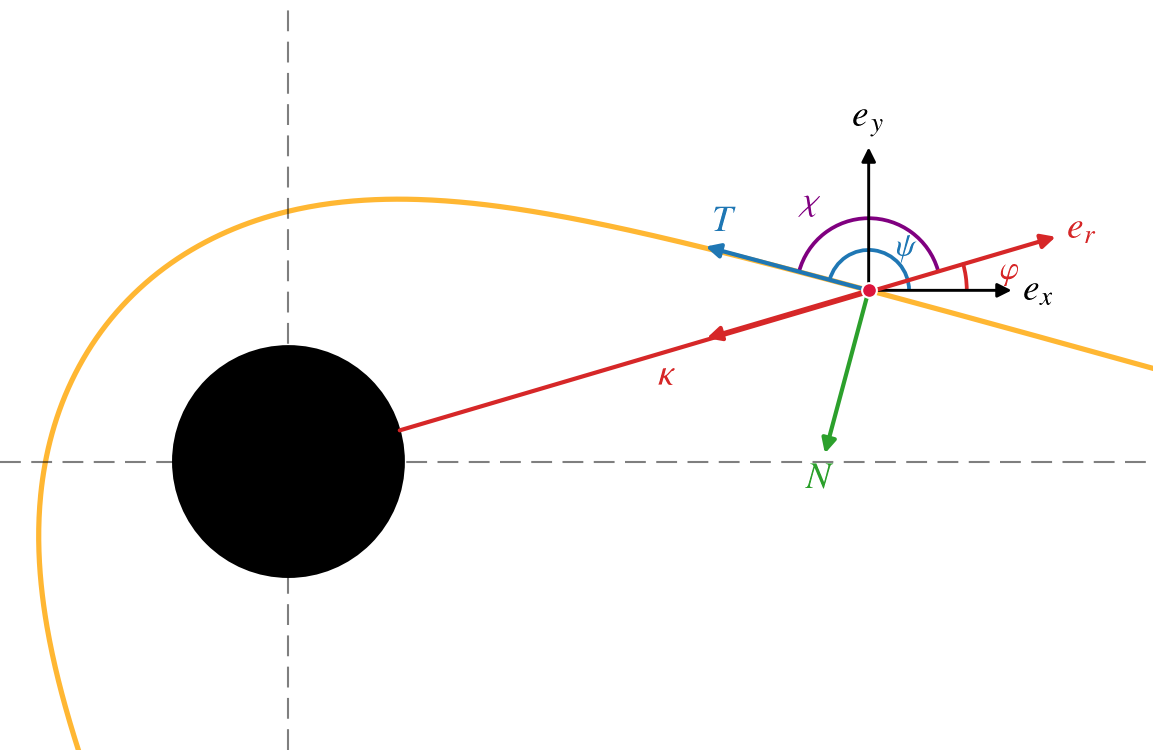}
    \caption{Schematic illustration of the radial curvature of the spatial projection of a null geodesic around a BH, evaluated in a reference Euclidean geometry. See Appendix~\ref{Appendix-Curvature} for details. }
    \label{fig:Spatial_Curvature}
\end{figure}

At each point P(\textbf{x}) along the projected trajectory, the unit tangent vector $\mathbf{T}$ and the corresponding left–oriented unit normal vector $\mathbf{N}$ are given as
\begin{equation}
    {\mathbf T} = \frac{{\rm d} x^{i}}{\rm d\ell_{\rm E}}\partial_i=\frac{\dot{x}^i}{\dot{\ell_{\rm E}}}\partial_i\, , \quad 
    {\mathbf N} = \epsilon^{i}{}_{j}\, T^{j}\,\partial_i,
\end{equation}
where $\epsilon^{i}{}_{j}$ generates a 90$^{\circ}$ counterclockwise rotation in the Euclidean plane. In the orthonormal polar basis ($\textbf{e}_r, \textbf{e}_{\varphi}$), these vectors read
\begin{equation}
{\mathbf T} \equiv \frac{{\rm d}{\mathbf x}/{\rm d}\tau}{|{\rm d}{\mathbf x}/{\rm d}\tau|}
    = \frac{\dot{r}\,{\mathbf e}_r + r\dot{\varphi}\,{\mathbf e}_\varphi}
{\dot{\ell_{\rm E}}},
    \quad {\mathbf N} = \frac{-r\dot{\varphi}\,{\mathbf e}_r + \dot{r}\,{\mathbf e}_\varphi}{\dot{\ell_{\rm E}}},
\end{equation}
where $\partial_r=\textbf{e}_r$, $\partial_{\varphi}=r\,\textbf{e}_{\varphi}$, and $\textbf{T}{\cdot} \textbf{N}=0$. Notice that $\mathbf N$ is generally not aligned with the radial direction, except at radial turning points or along circular trajectories, where its orientation, e.g. radially inward or outward, depends on the azimuthal direction of propagation. Equivalently, if $\psi$ is the continuously measured oriented tangent angle with respect to a fixed Cartesian frame, $\textbf{T}= \cos\psi\, \textbf{e}_x + \sin\psi\, \textbf{e}_y$ and $\textbf{N}= -\sin\psi\, \textbf{e}_x + \cos\psi\, \textbf{e}_y$ [see Fig.~\ref{fig:Spatial_Curvature}].

With these definitions, the curvature vector $\boldsymbol{K}=K^i\partial_i$ of the spatially projected trajectory with respect to the Euclidean reference plane is defined by
\begin{equation}
\begin{aligned}
    K^{i} = & T^{j}\nabla_jT^{i}\\
          = & \frac{{\rm d}^2 x^i}{{\rm d} \ell_{\rm E}^2 } + \Gamma^{i}_{jl}\,\frac{{\rm d} x^j}{{\rm d} \ell_{\rm E} }\,\frac{{\rm d} x^l}{{\rm d} \ell_{\rm E}},
\end{aligned}
\end{equation}
where $\nabla_j$ is the Levi–Civita connection and $\Gamma^{i}_{jl}$ are the Christoffel symbols with respect to the reference metric $q_{ij}$. Equivalently
\begin{equation}
\boldsymbol{K} \equiv \frac{{\rm d} \mathbf{T}}{{\rm d}\ell_{\rm E}} = \kappa_0\mathbf{N},
\qquad
\kappa_0=\frac{{\rm d}\psi}{{\rm d}\ell_{\rm E}}.\label{Eq:Curvature}
\end{equation}
The curvature vector of a spatially projected light ray is orthogonal to its unit tangent vector, $q_{ij}\,K^i\, T^j=0$. Thus, $\boldsymbol{K}$ provides an instantaneous measure of both the rate at which the unit tangent vector changes with a unit arclength and the direction of bending.

For a segment of a light ray parametrized by increasing $\varphi$, let $\chi$ denotes the oriented angle from the radial vector ${\mathbf e}_r$ to the tangent ${\mathbf T}$ (see Fig.~\ref{fig:Spatial_Curvature}). Since $\textbf{e}_r$ and $\textbf{T}$ make angles $\varphi$ and $\psi$, respectively, with $\textbf{e}_x$, we have $\psi = \varphi + \chi$, where $\chi=\text{atan2}(r, r')$, and 
\begin{equation}
 \frac{\rm d\psi}{\rm d \varphi} = \frac{r^2 +2 r'^2 - r r''}{r^2 + r'^2}.
\end{equation}
This gives\footnote{This expression is equivalent to the curvature of a $2D$ curve ($x(\tau), y(\tau)$) in Cartesian coordinate, $\kappa_0=\frac{\dot{x}\ddot{y}-\dot{y}\ddot{x}}{(\dot{x}^2+\dot{y}^2)^{3/2}}$.} 
\begin{equation}
\begin{aligned}
    \kappa_0 & = \frac{{\rm d}\psi}{{\rm d}\varphi}\frac{{\rm d}\varphi}{{\rm d}\ell_{\rm E}} = \frac{r^2\dot{\varphi}^{\,3} + 2\dot{r}^{\,2}\dot{\varphi} + r\dot{r}\ddot{\varphi} - r\ddot{r}\dot{\varphi}}{\left(\dot{r}^{\,2} + r^2\dot{\varphi}^{\,2}\right)^{3/2}}, \\
    \boldsymbol{K} &= \frac{r^2\dot{\varphi}^{\,3} + 2\dot{r}^{\,2}\dot{\varphi} + r\dot{r}\ddot{\varphi} - r\ddot{r}\dot{\varphi}}{\left(\dot{r}^{\,2} + r^2\dot{\varphi}^{\,2}\right)^{2}}\left(-r\dot{\varphi}\,{\mathbf e}_r + \dot{r}\,{\mathbf e}_\varphi\right).\label{Eq:Geodesic_Curvature0}
\end{aligned}
\end{equation} 
For null geodesics of the background spacetime, angular momentum conservation implies $\ddot{\varphi}=-2\dot{r}\dot{\varphi}/r$, whereby Eq.~\eqref{Eq:Geodesic_Curvature0} reduces to
\begin{equation}
\begin{aligned}
    \kappa_0        & = -\frac{r\dot{\varphi}\, a_r}{(\dot{r}^2+r^2\dot{\varphi}^2)^{3/2}},\\
    \boldsymbol{K}  & = -\frac{r\dot{\varphi}\, a_r}{(\dot{r}^2+r^2\dot{\varphi}^2)^{2}}\left(-r\dot{\varphi}\,{\mathbf e}_r + \dot{r}\,{\mathbf e}_\varphi\right).\label{Eq:Geodesic_Curvature1}
\end{aligned}
\end{equation}
The curvature vector $\boldsymbol K$ measures the local curvature of the spatially projected light ray relative to the Euclidean reference geometry. Owing to angular momentum conservation, the azimuthal component of the Euclidean acceleration with respect to the affine parameter vanishes, $a_\varphi=r\ddot\varphi+2\dot r\dot\varphi=0$, leaving the radial component $a_r=\ddot r-r\dot\varphi^2$ to govern the curvature of the projected trajectory. As a consistency check, a Euclidean straight line, $r=\xi/\sin\varphi$, with impact parameter $\xi$, yields $\boldsymbol{K}=0$. Likewise, radial geodesics ($\dot{\varphi}=0$) remain straight in the reference geometry and thus have vanishing curvature $\kappa=0$ and bending angle $\Delta\psi=0$. Nonradial geodesics ($\dot{\varphi}\neq0$) generally exhibit non-zero Euclidean curvature, except at points where $a_r=0$. At such points, projected trajectory is locally unbent and its bending angle is stationary [see Eqs.~\eqref{Eq:Geodesic_Curvature0} and \eqref{Eq:Curvature}].  

Although the sign of the signed curvature $\kappa_0$ distinguishes counterclockwise from clockwise turning for a given orientation of the trajectory, it does not determine whether the trajectory bends locally toward or away from the BH. To unambiguously characterize this bending independently of the direction of propagation, we project the curvature vector $\boldsymbol{K}$ onto the inward radial unit  vector, $\boldsymbol{n}=-\partial_r$, pointing towards the BH centre. The resulting inward radial curvature component is $\kappa=q_{ij}K^i\,n^j=-K^r$, which can also be read directly from Eq. (\ref{Eq:Geodesic_Curvature1}) as
\begin{equation}
\begin{aligned}
    \kappa\, \equiv\, & \boldsymbol{K}\cdot(-{\mathbf e}_r) = \frac{r\dot{\varphi}}{\dot{\ell}_{\rm E}}\kappa_0 \\
                    = & -\frac{r^2\dot{\varphi}^2}{(\dot r^2+r^2\dot\varphi^2)^2} a_r \\
                    = & \frac{\xi^2\left( r^3 (AB)_{,r} + \xi^2 A^2(2B^2-2B-rB_{,r})\right)}{2r(r^2+\xi^2A(B-1))^2}, \label{Eq:kappa}
\end{aligned}
\end{equation}
such that $\operatorname{sgn}(\kappa)=-\operatorname{sgn}(a_r)$ for nonradial trajectories. Thus, $\kappa>0$ ($\kappa<0$) indicates local bending toward (away from) the BH, irrespective of the azimuthal direction of propagation. 

To further eliminate the ambiguity in the sign of the bending angle arising from the orientation of the light trajectory, we introduce the factor $\text{sgn}(\dot{\varphi})$ in its definition, ensuring that bending toward the BH always contributes positively. From Eq.~(\ref{Eq:Curvature}), the bending angle  accumulated along a finite segment of the light trajectory is\footnote{For an asymptotic scattering trajectory in the Schwarzschild weak-field limit, this definition reproduces the leading-order deflection angle $\Delta\psi=\frac{4M}{|\xi|} +\mathcal{O}\left(\frac{M^2}{\xi^2}\right).$}
\begin{equation}
\begin{aligned}
    \Delta\psi(\tau_f;\,\tau_i) & \equiv \text{sgn}(\dot{\varphi})(\psi(\tau_f)-\psi(\tau_i))\\
        & = \text{sgn}(\dot{\varphi})\fint_{\tau_i}^{\tau_f} \kappa_0\,\sqrt{\dot{r}^2+r^2\dot{\varphi}^2}\, {\rm d}\tau\\
        & = \fint_{\tau_i}^{\tau_f}
    \frac{\kappa\,(\dot{r}^2+r^2\dot{\varphi}^2)} {r|\dot{\varphi}|}\,{\rm d}\tau.\label{Eq:Bending_Angle1}
\end{aligned}
\end{equation}
where $\operatorname{sgn}(\dot{\varphi})=\operatorname{sgn}(\xi)$ is conserved along any nonradial null geodesic. With this definition, inward and outward bending contribute positively and negatively, respectively, to the accumulated bending angle, irrespective of the azimuthal direction of propagation. The sign of $\kappa$ determines the local sense of bending, with $\operatorname{sgn}({\rm d}\Delta\psi/{\rm d}\tau) =\operatorname{sgn}(\kappa)$.

Consequently, the sign of $\kappa$ provides a local classification of gravitational lensing. 
\begin{itemize}
    \item For $\kappa > 0$, ingoing light rays bend locally toward the BH center, increasing the accumulated bending angle $\Delta\psi$––\textit{local convex lensing}
    \item For $\kappa < 0$, ingoing light rays bend locally away from the BH center, decreasing the accumulated bending angle $\Delta\psi$––\textit{local concave lensing}.
\end{itemize} 
The condition $\kappa=0$ identifies a point of vanishing local curvature at which ${\rm d}\Delta\psi/{\rm d}\tau=0$. A sign change in $\kappa$ across this point marks both an inflection point of the projected trajectory and a local extremum of $\Delta\psi$. Importantly, $\kappa$ does not determine the sign of $\Delta\psi$, but rather the sign of its rate of change. For example, $\kappa<0$ implies a local decrease in $\Delta\psi$, not necessarily $\Delta\psi<0$. Thus $\kappa > 0$ (or $\kappa < 0$) infers that the instantaneous tangent vector passes progressively farther towards (or away from) the BH center. These  distinctions underlie our characterization of gravitational lensing in Sec.~\ref{Sec:III}.

We evaluate the local radial curvature $\kappa(\tau)$ and accumulated bending angle $\Delta\psi(\tau)$ along numerically integrated null geodesics, comparing their evolution in the JP and Schwarzschild spacetimes in Fig.~\ref{fig:NGC_optical_scalars_detailed}. In Schwarzschild spacetime, $\kappa(\tau)\geq 0$ and $\Delta\psi(\tau)\geq 0$ throughout the trajectory, reflecting conventional convex lensing. In the JP spacetime, by contrast, $\kappa(\tau)$ can change sign, leading to a non-monotonic evolution of $\Delta\psi(\tau)$ and manifesting partial concave lensing. Since, the sign of $\kappa$ determines not the sign of the accumulated bending angle but that of its local rate of change. Locally concave lensing may therefore occur even along trajectories exhibiting a positive net deflection. For scattering trajectories, the zero crossings of $\kappa(\tau)$ occur in pairs on the ingoing and outgoing branches, marking local extrema of $\Delta\psi(\tau)$, as follows from Eq.~\eqref{Eq:Bending_Angle1} [pink dashed lines in Fig.~\ref{fig:NGC_optical_scalars_detailed}]. Notably, along the ingoing branch, the accumulated inward and outward bending contributions exactly cancel at a point where $\Delta\psi(\tau)=0$ (orange dashed line). A related cancellation, resulting in vanishing total deflection for light rays with finite impact parameters, has been reported in certain wormhole spacetimes violating the energy conditions \cite{Shaikh:2017zfl}.

Although $\kappa(\tau)<0$ over a finite trajectory segment does not necessarily imply global concave lensing, the JP BH considered here admits captured light rays with sufficiently small impact parameters for which $\kappa(\tau)<0$ throughout their trajectories, thereby exhibiting global concave lensing.


\section{Null Geodesic Congruence and Optical Deformation}\label{Appendix-NGC}
To further elucidate the geometrical effects of partial concave gravitational lensing, it is highly instructive to analyze the behavior of null geodesic congruences (NGC). In particular, optical scalars associated with the NGC provides a direct measure of how neighboring light trajectories focus or defocus as they propagate in the gravitational field.

In the BH exterior region $\mathcal{M}$, the tangent vector $k^{\mu}$ to a null geodesic is given in Eq.~(\ref{Eq.NGC1}), which by construction satisfies:
\begin{eqnarray}
    k^{\mu}k_{\mu}=0,\;\;k^{\mu}\nabla_{\mu}k^{\nu}=0.\label{Eq.NGC2}
\end{eqnarray}
We work throughout in the geometric-optics approximation, within which electromagnetic waves propagation is described by light rays tangent to $k^\mu$. A NGC is a smooth family of null geodesics such that exactly one member passes through each point of a sufficiently small regular region of $\mathcal{M}$, thereby defining a smooth tangent field $k^\mu$ \cite{Poisson:2009pwt, Wald:1984rg}. By Frobenius theorem, the congruence is hypersurface orthogonal if and only if $k_{[\mu}\nabla_{\nu}k_{\rho]}=0$. When this condition holds, as here, $k^\mu$ is locally normal to a family of null hypersurfaces $\Sigma\subset\mathcal{M}$ [see Sec.~2.4.3 of \cite{Poisson:2009pwt}]. Since a null normal is itself tangent to the corresponding hypersurface, $k^\mu$ is then both normal and tangent to $\Sigma$. The tangent space of $\Sigma$, therefore, contains the null direction generated by $k^\mu$ and two orthogonal spacelike directions associated locally with a $2D$ spacelike cross-section $\mathcal S\subset\Sigma$.

More generally, the optical properties of the congruence are naturally described on a $2D$ spacelike screen transverse to the propagation direction. To define this screen, we introduce an auxiliary null vector $N^\mu$, linearly independent of $k^\mu$, satisfying
\begin{equation}
k^\mu N_\mu=-1, \qquad k^\mu k_\mu=N^\mu N_\mu=0. \label{eq}
\end{equation}
For the hypersurface-orthogonal congruence considered here, $N^\mu$ may be chosen orthogonal to the $\mathcal S\subset\Sigma$, such that the screen coincides locally with the tangent space of $\mathcal S$. The corresponding screen metric is
\begin{equation}
    h_{\mu\nu} = g_{\mu\nu} + k_{\mu}N_{\nu} + N_{\mu}k_{\nu},\label{Eq:2D_Projector}
\end{equation}
which induces a positive–definite rank–2 metric on $\mathcal{S}$ orthogonal to both $k^\mu$ and $N^\mu$. The associated projector satisfies 
\begin{equation}
    h_{\mu\nu}k^{\nu} = h_{\mu\nu}N^{\nu} =0,\;\; h^{\mu}{}_{\sigma} h^{\sigma}{}_{\nu}=h^{\mu}{}_{\nu},
\end{equation}
such that $k_{\mu}X^{\mu}=N_{\mu}X^{\mu}=0, \; \forall X^{\mu} \in T_{\mathcal{S}}$. A convenient choice of $N^\mu$ is provided by the local rest frame of a static observer with four–velocity $u^{\mu}=\frac{1}{\sqrt{A}}\,\delta^{\mu}_{t}$. Relative to this observer, the null tangent of a light ray decomposes as
\begin{eqnarray}
    k^{\mu}=\mathcal{E}(u^{\mu} + s^{\mu}),
\end{eqnarray}
where $\mathcal{E}=-k^{\mu}u_{\mu}=E/{\sqrt{A}}$ is the locally measured photon energy and $s^{\mu}$ is its unit spatial propagation direction, satisfying $u^{\mu}s_{\mu}=0$ and $s^{\mu}s_{\mu}=1$. Choosing $N^\mu$ along the opposite spatial direction yields
\begin{equation}
    N^{\mu} = \frac{1}{2\mathcal{E}}(u^{\mu} - s^{\mu}),
\end{equation}
where the prefactor is fixed to satisfy $k^{\mu}N_{\mu}=-1$.
For the adopted normalization $E=1$, this becomes
\begin{equation}
    N^{\mu}=\delta^{\mu}_{t} - \frac{A}{2}k^{\mu}.
\end{equation}
The choice of $N^\mu$, and hence the screen projector in Eq.~(\ref{Eq:2D_Projector}), is not unique. This freedom, however, does not affect the intrinsic transverse optical properties of the NGC \cite{Poisson:2009pwt}.

\begin{figure}
    \centering
    \includegraphics[width=1.0\linewidth]{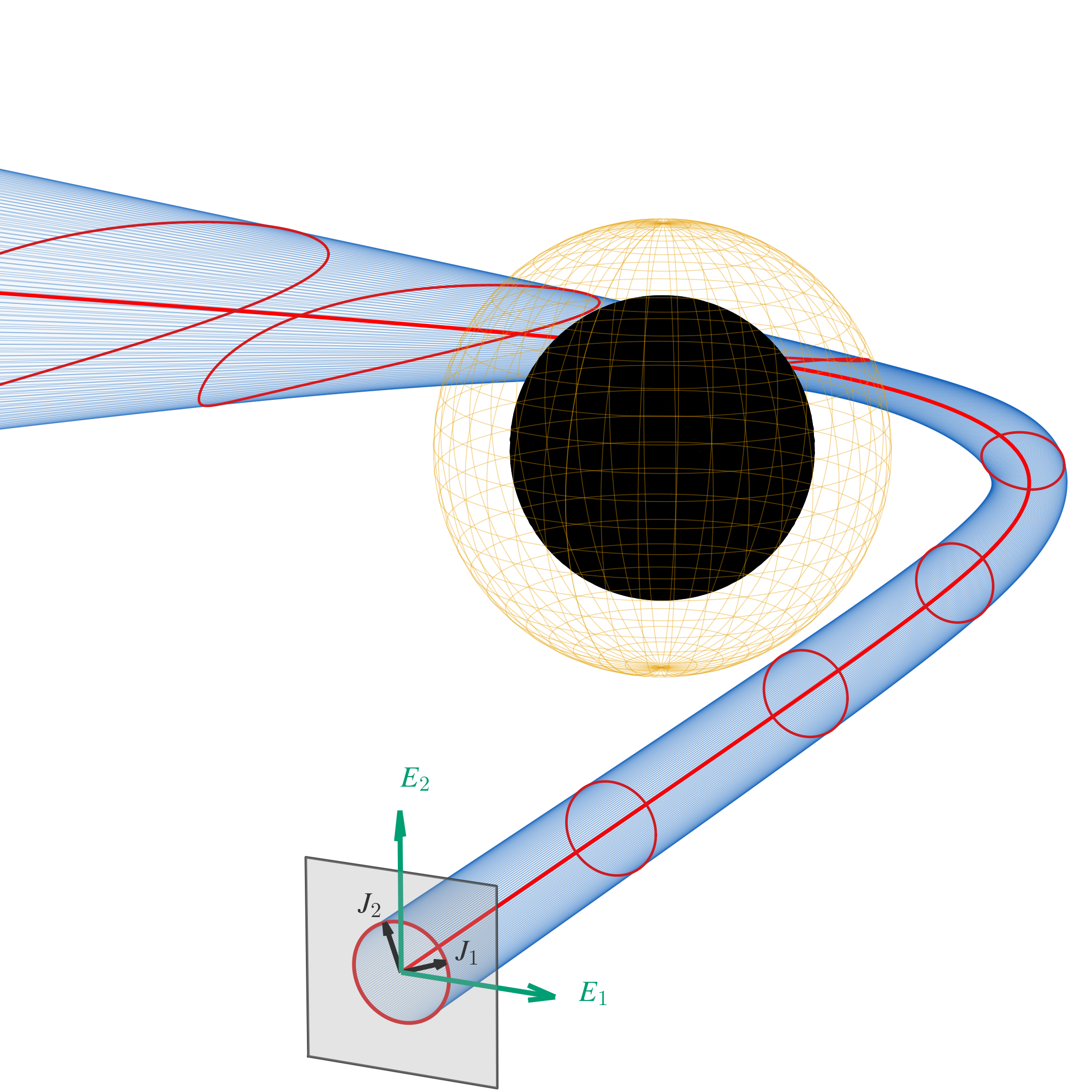}
    \caption{An infinitesimally narrow bundle of initially parallel light rays surrounding a fiducial null geodesic $x^\mu(\xi,\eta)$ (red ray) with fixed impact parameters, representing a null geodesic congruence (NGC) propagating around the BH. The black disk and orange wire-frame sphere represent the BH and photon sphere, respectively. A far away observer's screen is spanned by two orthonormal Sachs basis vectors, $E_1$ and $E_2$, parallel-transported along the fiducial geodesic. Two independent Jacobi fields' projection on the screen, $J_{1\perp}$ and $J_{2\perp}$, describe the transverse separation of neighboring rays and determine the evolution of the beam's cross-sectional area, shape, and orientation under gravitational lensing. The red closed curves illustrate the evolving beam cross-sections, revealing the tidal deformation and focusing induced by spacetime curvature.}
    \label{fig:NGC_Beam}
\end{figure}

To characterize the local transverse geometry of the congruence, we construct an infinitesimal bundle of ingoing null geodesics, hereafter referred to as a light beam, around a defined central ray with tangent vector $k^{\mu}_{-r, +\vartheta}(\tau, \eta, \xi)$ characterized by impact parameters $p^a=(\eta, \xi)$ (see Fig.~\ref{fig:NGC_Beam})\footnote{In an asymptotically flat spacetime, these impact parameters are directly related to cartesian coordinates on a distant observer's image plane.}. The rays are future-directed ($\dot{t}>0$) and initially propagate inward with increasing affine parameter $\tau$. Around the central ray, neighboring rays are generated by infinitesimal variations in the impact parameters $p^a$. All these neighboring rays, $k^{\mu}_{-r, +\vartheta}(\tau, \eta\pm \rm d\eta, \xi \pm \rm d\xi)$, satisfy the null geodesic conditions from Eq.~(\ref{Eq.NGC2}) and are initialized from a common $2D$ initial screen, with the same affine normalization. The resulting map $(\tau,p^a)\longmapsto x^\mu(\tau,p^a)$ defines a smooth local NGC wherever its differential remains non-singular. Along the beam, the transverse geometry is characterized by the screen-space metric $h_{\mu\nu}$ defined in Eq.~(\ref{Eq:2D_Projector}).

The infinitesimal separation between the central ray and neighboring rays, at equal affine parameter $\tau$, is defined by two linearly independent connecting vectors $J^{\mu}_{a}(\tau)$ \cite{Perlick:2004tq}:
\begin{eqnarray}
    J^{\mu}_a(\tau) = \left.\frac{\partial x^{\mu}}{\partial p^{a}}\right|_{\tau}.
\end{eqnarray}
By construction, these vectors commute with the null tangent vector $[k, J_a]^{\mu}=0$, and are Lie transported along the central ray, i.e., $\nabla_k J^{\mu}_a = \nabla_{J_a}k^{\mu}$. As connecting vectors of an affinely parametrized geodesic family, they are Jacobi fields. Since the light beam is initialized orthogonally to a $2D$ screen, the initial Jacobi fields are non-vanishing, $J^\mu_a(\tau_0)\neq0$, tangent to the screen, and encode the infinitesimal transverse separation of neighboring rays from the central ray.

To characterize the evolution of the transverse cross-section of the beam, we introduce orthonormal Sachs basis $E^{\mu}_{A}$ spanning the $2D$ screen \cite{1961RSPSA.264..309S}. These basis vectors are \textit{i}) unit orthonormal spacelike vectors $g_{\mu\nu}E^{\mu}_{A}E^{\nu}_{B}=\delta_{AB}$, \textit{ii}) generate the screen metric in spacetime coordinates $\delta^{AB}E_{A\mu}E_{B\nu}=h_{\mu\nu}$, \textit{iii}) normal to the central ray's tangent vector and the auxiliary null vector, $g_{\mu\nu}E^{\mu}_{A}k^{\nu}=g_{\mu\nu}E^{\mu}_{A}N^{\nu}=0$, and \textit{iv}) are parallel transported along the central light ray $k^{\mu}\nabla_{\mu}E^{\nu}_{A}=0$. Parallel transport preserves their orthogonality to $k^\mu$, thereby providing a nonrotating screen frame with respect to which the transverse deformation of the beam can be unambiguously described. The static observer introduced above provides a convenient local interpretation of the construction: it defines the initial transverse screen, from which the Sachs basis are parallel transported along the central ray.

In this frame, the transverse separation between the central and neighboring rays is described by the screen-projected Jacobi fields $J^{\mu}_{a\perp}=h^{\mu}{}_{\nu}J^{\nu}_{a}$, which satisfy $J^{\mu}_{a\perp}k_{\mu}=J^{\mu}_{a\perp}N_{\mu}=0$. Unlike the Sachs basis vectors, the projected Jacobi fields need not remain orthonormal; their evolving lengths and relative angle encode the size and shape of the beam cross-section, while their components in the Sachs basis specify its orientation. The connecting vectors $J^\mu_a$ are Lie transported, whereas the Sachs basis $E^{\mu}_A$ are parallel transported along $k^{\mu}$. Throughout, we use $A,B=1,2$ for Sachs screen indices and $a,b=1,2$ to label the two independent Jacobi fields.

The transverse geometry of the light beam is encoded in the inner products of the projected Jacobi fields, which define the $2\times 2$ Gram matrix $\mathcal{G}$,
\begin{eqnarray}
    \mathcal{G}_{ab} = g_{\mu\nu} J^{\mu}_{a\perp}J^{\nu}_{b\perp} = h_{\mu\nu}J^{\mu}_{a}J^{\nu}_{b}.
\end{eqnarray}
The matrix $\mathcal{G}$ determines the lengths and relative angle of the transverse separation vectors and, hence, the instantaneous size and shape of the beam cross-section. To describe the evolution of the projected Jacobi fields along the beam, we first expand them in the Sachs basis as
\begin{equation}
    J^{\mu}_{a\perp}= D^{A}{}_{a}E^{\mu}_{A},
\end{equation}
where $D^{A}{}_{a}=E^{A}_{\mu} J^{\mu}_{a\perp}=E^A_\mu J^\mu_a$ form a $2\times 2$ Jacobi matrix $\mathcal{D}$. The latter maps infinitesimal separations in the $2D$ ray-label space to physical transverse separations on the screen, thereby encoding the instantaneous transverse deformation of the light beam along its propagation. By orthonormality of the Sachs basis, the two matrices are related by
\begin{equation}
    \mathcal{G}_{ab}=\delta_{AB} D^{A}{}_{a}D^{B}{}_{b},\;\; \mathcal{G}=\mathcal{D}^{\text{T}}\mathcal{D}.
\end{equation}

The transverse evolution of the congruence is governed by geodesic deviation. Accordingly, the Jacobi vectors $J^{\mu}_{a}$, their screen–space projections $J^\mu_{a\perp}$, and the Jacobi matrix $\mathcal D$ all satisfy the geodesic deviation equation:
\begin{equation}
\begin{aligned}
    & \frac{{\rm D^2} J^{\mu}_{a}}{\rm D\tau^2} = R^{\mu}{}_{\nu\alpha\beta}\,k^{\nu}\,k^{\alpha}\,J^{\beta}_{a},\quad \frac{{\rm D^2} J^{\mu}_{a\perp}}{\rm D\tau^2} = h^{\mu}{}_{\nu}\frac{{\rm D^2} J^{\nu}_{a}}{\rm D\tau^2}, \\
    & \frac{{\rm d^2} D^{A}{}_{a}}{\rm d\tau^2} = \mathcal{R}^{A}{}_{B}\,D^{B}{}_{a},
\end{aligned}\label{Eq:Sach_Eqs}
\end{equation}
where ${\rm D}/{\rm D}\tau=k^{\mu}\nabla_{\mu}$ is the directional covariant derivative along the null geodesics, $R^{\mu}{}_{\nu\alpha\beta}$ is the Riemann tensor, and $\mathcal{R}_{AB}=R_{\mu\nu\rho\sigma}\,E^{\mu}_{A}\,k^{\nu}\,k^{\rho}\,E^{\sigma}_{B}$ is the Sachs optical tidal matrix. These equations describe the curvature-induced relative transverse acceleration of neighboring null rays and hence the transverse deformation of the beam\footnote{For a nearly critical light ray with impact parameter $\xi$ and initial radial displacement $\delta r(0)$ from the unstable photon sphere at $r_{\rm p}$, the radial deviation evolves as $\delta r(\tau)=\delta r(0)e^{\pm\kappa_{\rm p}\tau}$, where $\kappa_{\rm p}=\left.\sqrt{(2A-r^2A'')/(2r^2A^2B)}\right|_{r_{\rm p}}$ is the photon sphere lensing Lyapunov exponent. Kocherlakota et. al.~\cite{Kocherlakota:2024hyq} have shown that this exponential behavior follows from the radial component of the Jacobi (geodesic deviation) equation~\eqref{Eq:Sach_Eqs}. Jacobi matrix $\mathcal{D}$ exhibits a similar evolution along the affine parameter.}. In a vacuum BH exterior, the Ricci contribution to the optical tidal field vanishes, leaving the Weyl curvature as the sole source of optical tidal deformation responsible for shear and, through the evolution of the beam, the formation of caustics.

For the numerical implementation, rather than solving Eq.~(\ref{Eq:Sach_Eqs}) directly, we evolve an equivalent system of first-order differential equations. Introducing $V^\mu_a = \frac{\partial k^\mu}{\partial p^a}$, this is:
\begin{equation}
\begin{aligned}
    & \frac{{\rm d}x^\mu}{{\rm d}\tau} =  k^{\mu},\\
    & \frac{{\rm d}k^\mu}{{\rm d}\tau} = -\Gamma^{\mu}_{\nu\rho} k^{\nu} k^{\rho}, \\
    & \frac{{\rm d}J^\mu_a}{{\rm d}\tau} = V^\mu_a ,\\
    & \frac{{\rm d}V^\mu_a}{{\rm d}\tau} = - (\partial_\sigma\Gamma^{\mu}_{\nu\rho})k^\nu k^\rho J^\sigma_a - 2\Gamma^{\mu}_{\nu\rho} k^\nu V^\rho_a,\\
    & \frac{{\rm d}E^\mu_A}{{\rm d}\tau} = -\Gamma^{\mu}_{\nu\rho} k^{\nu} E^{\rho}_A.
\end{aligned}\label{Eq.Jacobi_Eqs}
\end{equation}
These equations are integrated simultaneously along the central ray. The evolution equations for $(J^\mu_a, V^\mu_a)$ are equivalent to the covariant Jacobi equation and directly describe the infinitesimal separation of neighboring rays. This approach avoids reconstructing $J^\mu_a$ from finite differences of independently evolved trajectories, which can become inaccurate in regions of rapid geodesic separation, particularly near circular photon orbits, where resolving the infinitesimal-separation limit while maintaining numerical precision can become challenging. In our implementation, finite differences are used only to evaluate the initial data at $\tau=\tau_i$
\begin{equation}
    J^\mu_a(\tau_i) = \left.\frac{\partial x^\mu}{\partial p^a}\right|_{\tau_i},
\quad V^\mu_a(\tau_i) = \left.\frac{\partial k^\mu}{\partial p^a}\right|_{\tau_i},
\end{equation}
where $J^\mu_a(\tau_i)\neq 0$, and their subsequent evolution is governed by Eq.~(\ref{Eq.Jacobi_Eqs}).

To characterize the transverse deformation of the beam, we construct the Jacobi matrix from the numerically evolved fields $J^\mu_a(\tau)$ and $E^\mu_A(\tau)$ as
\begin{equation}
    D^A{}_a = J^\mu_a E^{A}_{\mu}.
\end{equation}
Since the Sachs basis is parallel transported along the central ray, ${\rm D}E^\mu_A/{\rm D}\tau=0$, the time evolution of the Jacobi matrix follows directly from that of the Jacobi fields: 
\begin{equation}
    \dot D^A{}_a = \frac{{\rm D}J^\mu_a}{{\rm D}\tau} E^A_{\mu} = (V^{\mu}_a + \Gamma^{\mu}_{\nu\rho}k^{\nu}J^{\rho}_a)E^{A}_{\mu}.
\end{equation}
Both $\mathcal D$ and $\dot{\mathcal D}$ are thus obtained directly from the numerically evolved geodesic flow. 

This eventually allows us to define the optical deformation matrix $\mathcal B = \dot{\mathcal D}\, \mathcal D^{-1}$, which determines the instantaneous rate of transverse deformation of the beam wherever $\det\mathcal D\neq0$. Because $\mathcal B$ is evaluated in a parallel-transported orthonormal Sachs frame, it is free from spurious coordinate distortions or rotations of the screen basis along the beam. Under a constant rotation of the Sachs basis, $\mathcal B$ transforms by an orthogonal similarity transformation, leaving its scalar invariants unchanged. It decomposes as
\begin{equation}
    \mathcal B_{AB} = \frac{1}{2}\Theta\,\delta_{AB} + \sigma_{AB} + \omega_{AB},
\end{equation}
such that its trace defines the isotropic expansion, $\Theta={\mathcal B}^{A}{}_{A}$, which measures the fractional rate of change of the transverse cross-section area; its symmetric trace-free part defines the shear, $\sigma_{AB}=\mathcal B_{(AB)} - \frac{1}{2}\Theta\delta_{AB}$, which measures area-preserving anisotropic deformation of the cross-section, and its antisymmetric part defines the twist, $\omega_{AB}=\mathcal B_{[AB]}$, which characterizes the local rotation of rays within the screen. Together, these quantities fully characterize the local first-order gravitational-lensing deformation of the light beam. 

The decomposition can be rewritten explicitly as
\begin{equation}
    \mathcal{B}_{AB}= \left(\begin{matrix}
\Theta/2 + \sigma_+ & \sigma_{\times} + \omega \\
\sigma_{\times} - \omega & \Theta/2 - \sigma_+
\end{matrix}\right),
\end{equation}
where $\sigma_{11}=-\sigma_{22}\equiv \sigma_{+}$,\, $\sigma_{12}=\sigma_{21}\equiv \sigma_{\times}$, and $\omega_{12} = -\omega_{21} = \omega$. The shear amplitude
$\sigma\equiv\sqrt{\sigma_+^2+\sigma_{\times}^2}$
determines the eigenvalues $\pm\sigma$ of the shear tensor. The quantities $\Theta, \sigma, \omega$ are collectively known as the optical scalars, and their evolution is governed by the Sachs optical equations \cite{Poisson:2009pwt}. In particular, the expansion scalar obeys the null Sachs-Raychaudhuri equation \cite{1961RSPSA.264..309S,Raychaudhuri:1955}
\begin{equation}
    \frac{\rm d \Theta}{\rm d \tau} = -\frac{1}{2}\Theta^2 - \sigma_{AB}\,\sigma^{AB} + \omega_{AB}\,\omega^{AB} - R_{\mu\nu}k^{\mu}k^{\nu}.\label{Eq:AKR Eq}
\end{equation}
This equation identifies the distinct contributions to the evolution of the beam expansion. 

For the hypersurface-orthogonal light beam considered here, the twist vanishes identically. In vacuum Schwarzschild spacetime, Eq.~(\ref{Eq:AKR Eq}) then implies that an initially \textit{non-expanding} ingoing beam ($\Theta(\tau_i)\leq 0$) remains converging ($\Theta(\tau)<0$) throughout its trajectory ($\tau>\tau_i$) until a caustic is reached. At a caustic, the cross-sectional area of the beam vanishes and $\Theta\to -\infty$. More generally, the same conclusion follows in a non-vacuum spacetime satisfying the null convergence condition $R_{\mu\nu}k^{\mu}k^{\nu}\geq 0$, leading to the familiar behavior of convex gravitational lensing---a monotonically decreasing expansion of the ingoing NGC with the increasing affine parameter. The situation can differ qualitatively when the null convergence condition is violated $R_{\mu\nu}k^{\mu}k^{\nu}<0$. In this case, the Ricci-curvature contribution to Eq.~(\ref{Eq:AKR Eq}) can potentially overcome the focusing contributions from $\Theta$ and $\sigma$, yielding $\rm d\Theta/\rm d\tau >0$, and therefore a beam that is initially non-expanding may undergo a finite interval of defocusing and, if $\Theta$ becomes positive, subsequent expansion.

The Gram matrix $\mathcal{G}$ and the Jacobi matrix $\mathcal{D}$ encode complementary information about the transverse geometry of the beam. The former determines the lengths and relative angle of the Jacobi vectors and hence the area and shape of the beam cross-section. However, since $\mathcal G=\mathcal D^{\rm T}\mathcal D$, it is invariant under rotations of the Sachs basis, and therefore does not retain the overall orientation of the beam relative to Sachs basis. This orientation information is carried by $\mathcal D$. In particular, the normalized transverse area scales as 
\begin{equation}
    \mathcal A = |\det\mathcal D| = \sqrt{\det\mathcal G}.\label{Eq.Area}
\end{equation}
An overall constant rescaling of the Jacobi fields rescales $\mathcal A$, but leaves its fractional evolution and the optical scalars invariant. The absolute value in Eq.~(\ref{Eq.Area}) ensures that the physical area remains non-negative even when the signed Jacobi determinant changes sign after crossing a caustic. Away from caustics, where $\mathcal D$ is invertible, the fractional rate of change of the transverse area defines the expansion scalar
\begin{equation}
\begin{aligned}
    \Theta & = \frac{1}{\mathcal A}\frac{{\rm d}}{{\rm d}\tau}{\mathcal A} = \frac{{\rm d}}{{\rm d}\tau} \ln|\det\mathcal D| = {\rm tr} \left(\mathcal{B}\right),\\
    \Rightarrow \;\mathcal{A}(\tau_f) & = \mathcal{A}(\tau_i)\exp\big(\int_{\tau_i}^{\tau_f}\Theta\,\rm d\tau\big),
\end{aligned}
\end{equation}
provided the integration interval contains no caustics. Accordingly, $\Theta>0,\, \Theta=0,$ and $\Theta<0$ correspond, respectively, to an increasing, instantaneously stationary, and decreasing beam area. Note that $\Theta=0$ does not imply vanishing optical deformation, as nonzero shear can distort the beam while instantaneously preserving its area.

\begin{figure*}
    \centering
    \includegraphics[width=1.0\linewidth]{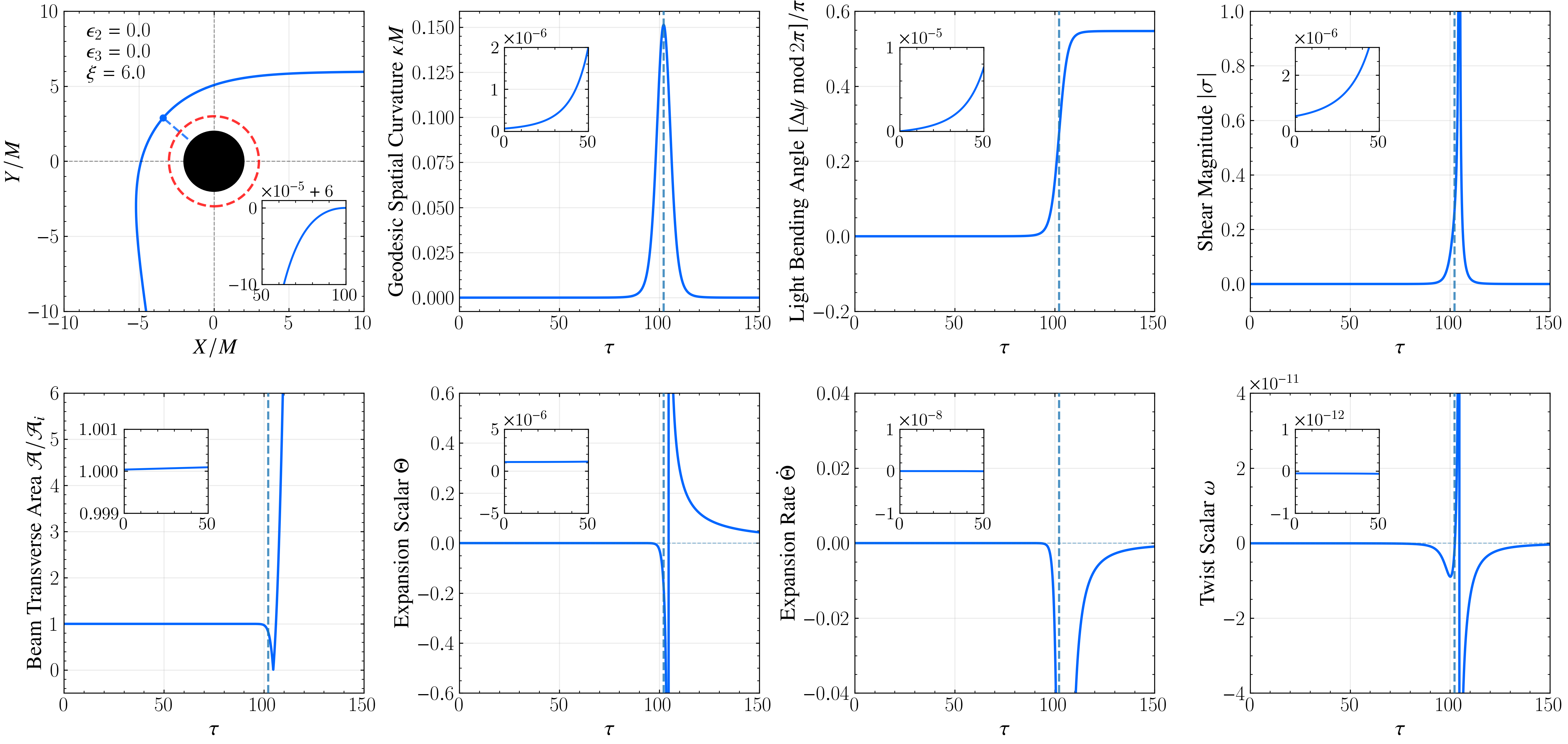}\\
    \includegraphics[width=1.0\linewidth]{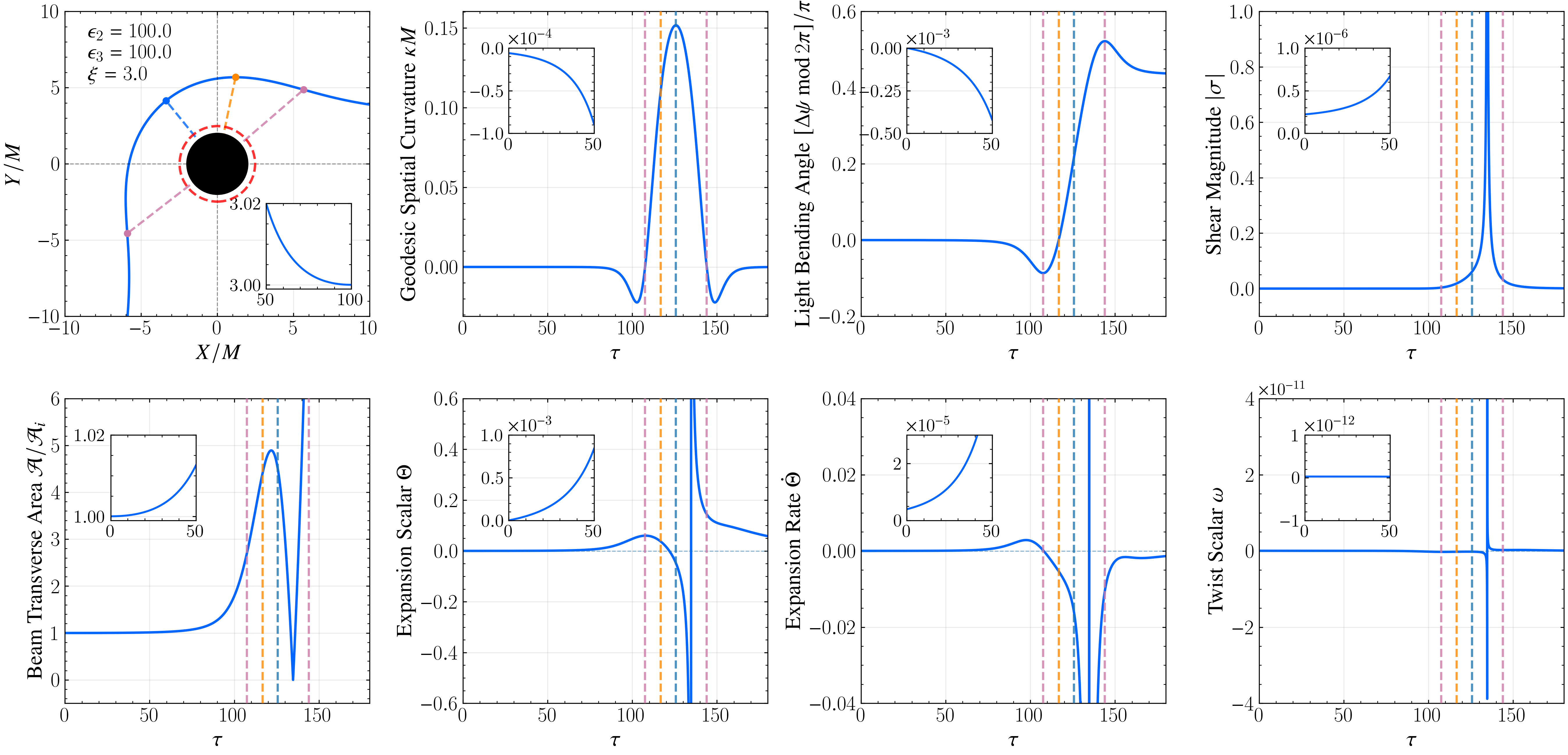}
    \caption{Comparison of gravitational lensing and optical scalars for Schwarzschild (top two rows) and JP (bottom two rows) BHs. From left to right, the panels show a fiducial null geodesic trajectory, its local radial spatial curvature $\kappa$ in a reference Euclidean geometry, the accumulated bending angle $\Delta\psi$, and the shear magnitude $|\sigma|$ (upper rows), followed by the beam cross-section area $\mathcal{A}$ normalized to its initial value, $\mathcal A/\mathcal{A}_i$, expansion scalar $\Theta$, expansion rate $\dot{\Theta}$, and twist scalar $\omega$ (lower rows). The optical scalars characterize a screen-initialized NGC centered around the fiducial null geodesic. In Schwarzschild spacetime, the spatial radial curvature remains directed toward the BH, producing exclusively \textit{convex lensing} and a monotonically increasing bending angle. The light beam progressively focuses, with its cross-section area decreasing and eventually vanishing at a caustic, where $\Theta$, $\dot{\Theta}$, and $|\sigma|$ diverge. In contrast, the JP spacetime exhibits an initial \textit{concave-lensing} regime, characterized by radially outward-directed spatial curvature ($\kappa<0$) and negative accumulated bending ($\Delta\psi<0$), followed by a transition to convex lensing only near the BH. The sign of $\kappa$ determines the instantaneous direction of bending, with its zero crossings (pink dashed lines) marking local extrema of $\Delta\psi$ and delineating transitions between concave and convex lensing. Blue dashed lines mark the points of closest approach to the BH, where $\kappa$ attains its peak value. Orange dashed line identifies a point where the net accumulated bending angle vanishes. Similarly, NGC initially expands, reaches a maximum transverse area, before undergoing strong focusing and caustic formation, as reflected in the non-monotonic evolution of $\mathcal A$, $\Theta$ and $\dot{\Theta}$. The condition $\Theta=0$ identifies the extremum of the beam area (away from caustics), whereas $\mathcal A=0$ or $\Theta\to -\infty$ identifies the caustic. The twist scalar $\omega$ vanishes identically in both spacetimes for the chosen initially screen-orthogonal NGC. Notice that a distinctive feature of partial concave lensing is that light rays exhibit a phase of zero curvature (pink line), zero bending (orange line), vanishing expansion, and a vanishing expansion rate in the strong-gravity regime before hitting a caustic. A light beam undergoes both focusing and defocusing in JP spacetime, revealing its rich lensing phenomenology.}
\label{fig:NGC_optical_scalars_detailed}
\end{figure*}

Figure~\ref{fig:NGC_optical_scalars_detailed} compares the propagation of a fiducial light ray and the optical deformation of a surrounding light beam (NGC) in the Schwarzschild and JP spacetimes. In Schwarzschild spacetime, the ingoing light ray continuously bends toward the BH, as indicated by the positive radial curvature $\kappa$ of its spatially projected trajectory in the Euclidean reference geometry and the monotonic increase in the accumulated bending angle $\Delta\psi$. The accompanying light beam undergoes gravitational focusing, with a monotonically decreasing transverse cross-sectional area and expansion scalar, such that $\mathcal{A} < \mathcal{A}_i$ and $\Theta < 0$. The curvature $\kappa$ reaches its maximum at the radial turning point, beyond which the congruence develops a caustic, where $\mathcal{A}$ vanishes and both the expansion and shear diverge. In the JP spacetime, by contrast, the ingoing light ray initially bends away from the BH, with $\kappa<0$ and $\Delta\psi<0$, accompanied by gravitational defocusing of the surrounding beam, with $\mathcal{A}>\mathcal{A}_i$ and $\Theta>0$. Closer to the BH, the light ray transitions to inward bending, while the beam enters a focusing regime, as evidenced by the reversal in the signs of $\kappa$ and $\Theta$ and the subsequent decrease in $\mathcal{A}$ below its initial value. The scattered light ray thus exhibits successive phases of outward, inward, and outward bending, manifesting what we term \textit{partial concave gravitational lensing}, accompanied by corresponding phases of defocusing, focusing, and renewed defocusing of the surrounding congruence. The non-monotonic evolution of the expansion scalar reflects the competition between the defocusing contribution of the negative Ricci contraction, $R{\mu\nu}k^\mu k^\nu<0$, and the focusing contributions of the quadratic expansion and shear terms in the null Raychaudhuri equation.

It is important to distinguish a radial turning point of the fiducial light ray from a caustic of the light beam. A radial turning point, characterized by $\dot{r}=0$, does not, by itself, imply degeneracy of the transverse Jacobi map. Provided $\det\mathcal{D}\neq0$ and the Jacobi map and its derivative remain regular, both the cross-sectional area $\mathcal{A}$ and the expansion $\Theta$ remain finite. A caustic, by contrast, occurs when the transverse Jacobi fields become linearly dependent, rendering the Jacobi map singular \cite{Hawking:1973uf}. As a caustic is approached, $\det\mathcal{D}\to0$ and hence $\mathcal{A}\to0$, while the expansion $\Theta$ generally diverges. At the caustic itself, the optical deformation matrix $\mathcal{B}=\dot{\mathcal{D}}\mathcal{D}^{-1}$ is ill-defined owing to the noninvertibility of $\mathcal{D}$.

A radial NGC ($\eta=\xi=0$) exhibits isotropic transverse deformation and is therefore shear-free. For a non-radial NGC, the tidal field generally acts differently along the two transverse directions of the Sachs screen, causing neighboring rays to undergo unequal stretching and thereby producing anisotropic deformation and nonzero shear. The shear vanishes when the transverse deformation is instantaneously isotropic, corresponding to equal tidal stretching along the two principal directions of the screen.

Note that the Sachs–Raychaudhuri describes the evolution of neighboring geodesics in NGC, whereas the radial curvature $\kappa$ and the instantaneous bending angle $\Delta\psi$, discussed in Appendix~\ref{Appendix-Curvature}, describe the net direction change of an individual geodesic.

\section{Discussion on Shadow Size}\label{Appendix-Shadow}
For a static, spherically symmetric, asymptotically flat spacetime of the form (\ref{JP-Metric}), the optical scaling $\alpha\equiv R_{\rm Sh}/r_{\rm p}=1/\sqrt{A(r_{\rm p})}$ quantifies the optical enlargement or contraction of the shadow relative to the shadow-defining unstable photon sphere of radius $r_{\rm p}$. The same metric function governs the gravitational frequency shift, $1+z=1/\sqrt{A(r)}$, of photons emitted by a static source at $r$ and received at infinity. Thus, at fixed $r_{\rm p}$, $A(r_{\rm p})<1$ corresponds to gravitational redshift and $R_{\rm Sh}>r_{\rm p}$, whereas, $A(r_{\rm p})>1$ corresponds to gravitational blueshift and $R_{\rm Sh}<r_{\rm p}$. Since $A(r_{\rm h})=0$, $A(r)\to 1$ as $r\to\infty$, and the photon sphere condition requires $r_{\rm p}A'(r_{\rm p})=2A(r_{\rm p})>0$, the condition $R_{\rm Sh} < r_{\rm p}$ necessarily implies a non-monotonic $A(r)$ with at least one maximum exterior to $r_{\rm p}$, and the regions of gravitational redshift and blueshift outside the horizon. Non–monotonicity of $A(r)$ is therefore a necessary, but not sufficient, condition for $R_{\rm Sh} < r_{\rm p}$.

In the regime $A(r_{\rm p})\gg1$, optical contraction becomes pronounced, yielding a shadow substantially smaller than the photon sphere radius, $R_{\rm Sh}\ll r_{\rm p}$. In the formal limit $A(r_{\rm p})\to\infty$, the optical scaling vanishes, $\alpha\to0$, and the shadow radius approaches zero provided $r_{\rm p}$ remains finite. This suppression is purely geometrical, independent of the radiative properties of the surrounding plasma. Nevertheless, regularity of the static BH exterior ensures $0 < A(r_{\rm p}) < \infty$, and hence a finite, nonzero shadow radius for each individual spacetime, without imposing, by itself, a universal positive lower bound on $\alpha$.

These considerations provide a complementary perspective on the relationship between the nature of ultracompact objects, the existence of photon spheres, and the formation and size of shadows. Several horizonless ultracompact objects (HUCOs) possessing unstable photon spheres exhibit BH-like shadows whose boundaries are determined by the critical impact parameter \cite{Saurabh:2026ukk, Dihingia:2024cch, Kumar:2020ltt, Shaikh:2018lcc, Shaikh:2018kfv}. However, the existence of unstable photon sphere in HUCO spacetime can give rise to a critical curve without necessarily producing a BH-like shadow  \cite{Eichhorn:2022fcl,Sakai:2014pga, Xia:2026lns}. Conversely, even naked singularities devoid of photon spheres can cast finite-size shadows when the null effective potential approaches a finite, nonzero value at the singularity that determines the photon-capture threshold \cite{Dey:2020bgo, Joshi:2020tlq}. These examples demonstrate that neither an event horizon nor an unstable photon sphere is individually necessary for shadow formation. Rather, the geometrical shadow is governed by the global capture properties of null trajectories, while its observational manifestation additionally depends on the dynamics and radiative properties of the surrounding plasma.

For BHs within the class of spacetimes considered here, the existence of at least one exterior unstable photon sphere is guaranteed under suitable regularity and non-degeneracy conditions \cite{Carballo-Rubio:2024uas}. However, as demonstrated in this work, the existence and size of a photon sphere do not uniquely determine the shadow size. Concave gravitational lensing can substantially suppress the asymptotic shadow radius even at a fixed photon sphere radius, with $R_{\rm Sh}\ll r_{\rm p}$ when $A(r_{\rm p})\gg1$. Energy-condition-violating gravitating fields provide a possible mechanism for realizing such optically contracted shadows \cite{KumarWalia:2026hza,Cvetic:2016bxi,Yang:2019zcn}. Although such fields can suppress the optical scaling below its Schwarzschild value of $\alpha=\sqrt{3}$, the magnitude of this suppression is governed by the specific spacetime geometry, with $\alpha>0$ ensured by the regularity of the static BH exterior.

\begin{figure}
    \centering
    \includegraphics[width=1\linewidth]{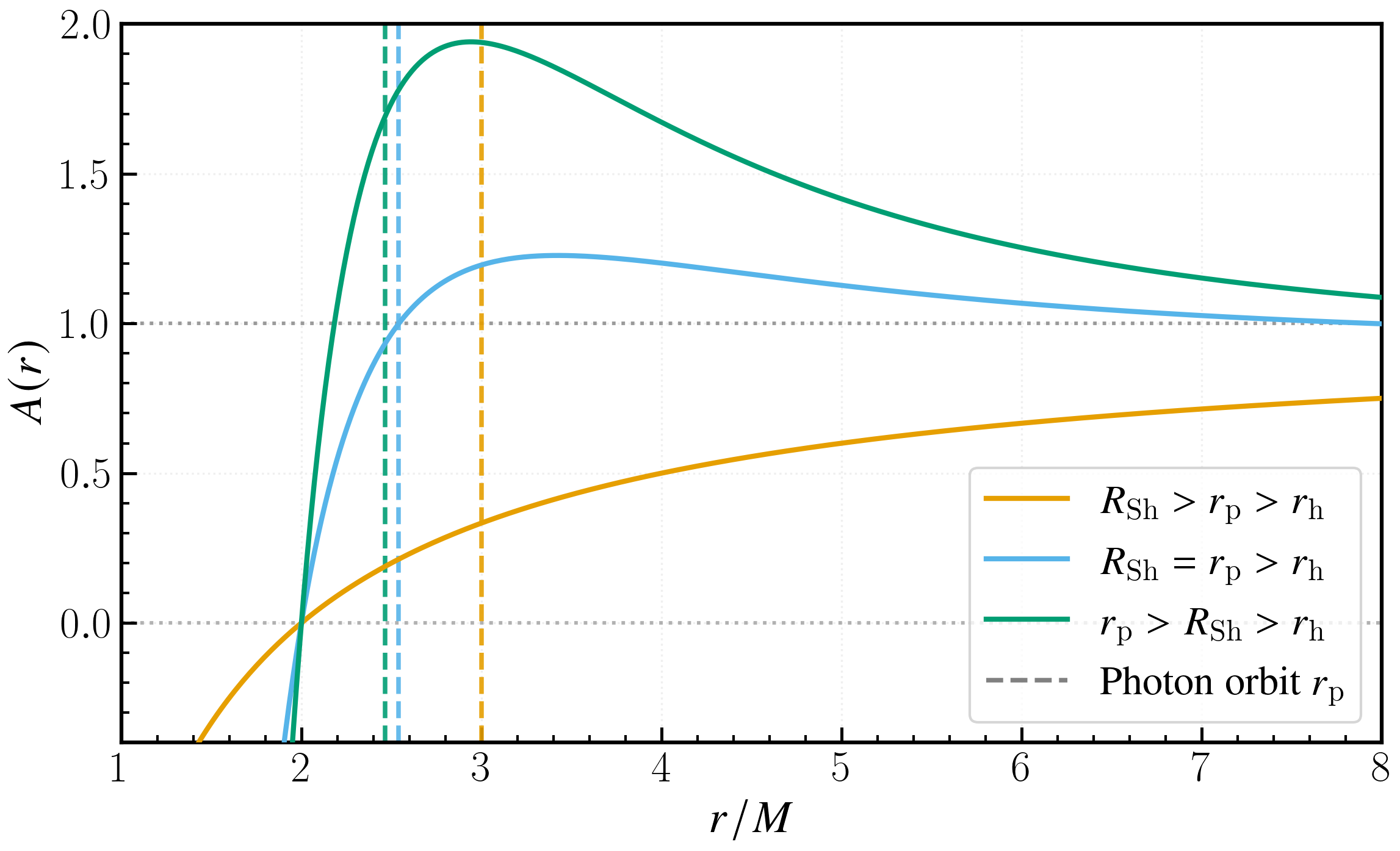}
    \caption{The value of the redshift function at the photon sphere (vertical dashed lines) determines the optical scaling factor, $\alpha=1/\sqrt{A(r_{\rm p})}$, relating the photon sphere radius to the apparent shadow radius. The condition $A(r_{\rm p})=1$ thus defines the boundary between the regimes $R_{\rm Sh}>r_{\rm p}$ and $R_{\rm Sh}<r_{\rm p}$.}
    \label{fig:Redshit}
\end{figure}


\bibliography{PRD_Refs}
\end{document}